\documentclass[aps,prx,reprint,longbibliography,superscriptaddress,nofootinbib,floatfix]{revtex4-2}

\usepackage{amsmath,amssymb,bm}
\usepackage{graphicx}
\usepackage{booktabs}
\usepackage{array}
\usepackage{xcolor}
\usepackage[normalem]{ulem}
\definecolor{revisionorange}{RGB}{190,85,0}

\usepackage{placeins}
\usepackage{hyperref}
\hypersetup{hidelinks}
\usepackage{siunitx}

\newcommand{\avg}[1]{\left\langle #1 \right\rangle}
\newcommand{\var}{\operatorname{Var}}

\newcommand{\dd}{\mathrm d}

\newcommand{\phiE}{\phi_{\mathrm{E}}}
\newcommand{\Cel}{C_{\mathrm{el}}}

\newcolumntype{P}[1]{>{\raggedright\arraybackslash}p{#1}}

\graphicspath{{../}}
\begin{document}
\title{Ensemble-dependent interfacial capacitance of Pt(111)\\
from fixed-charge atomistic simulations}
\author{Nicolas G. H\"ormann}
\email{hoermann@fhi.mpg.de}
\affiliation{Fritz-Haber-Institut der Max-Planck-Gesellschaft, Berlin, Germany}
\author{Nicolas Bergmann}
\affiliation{Fritz-Haber-Institut der Max-Planck-Gesellschaft, Berlin, Germany}
\author{Karsten Reuter}
\affiliation{Fritz-Haber-Institut der Max-Planck-Gesellschaft, Berlin, Germany}

\date{\today}
\begin{abstract}
The differential capacitance describes how an electrode's mean charge responds to the applied potential. Fixed-charge atomistic simulations naturally determine the differential inverse capacitance, the change in mean electrode potential with charge. Here, we obtain both responses for a single Pt(111)-water interface from fixed-charge molecular dynamics simulations, using a RAZOR machine-learned interatomic potential. From the same simulation data, we combine information across imposed charge states via free energy reweighting techniques and use the analytical relation between constant-charge and constant-potential partition functions to obtain both responses with the necessary statistical precision. From this analysis, we find negative constant-charge inverse capacitances as opposed to a broad, positive constant-potential capacitance peak of approximately $48~\mu{\rm F\,cm^{-2}}$. As we show, these apparently conflicting responses remain thermodynamically consistent and are tightly connected with a nonconvex excess free energy and bimodal equilibrium charge distribution in the constant-potential ensemble. This comparison demonstrates that taking the reciprocal of the fixed-charge inverse capacitance does not need to yield the constant-potential capacitance, particularly for the finite simulation cells typically studied.
\end{abstract}
\maketitle
\section{Introduction}

The electrode potential $\phiE$ and differential capacitance $C$ describe how an electrified interface responds to charging. Their accuracy affects predictions of interfacial structures, compositions, and electrochemical reaction energetics. 

Two complementary ensembles provide access to this response: In constant-potential simulations, the electrode potential is imposed and the electrode charge fluctuates \cite{TodorovaWippermannNeugebauer2026}. The natural response is the differential capacitance, $\partial\avg q_{\phiE}/\partial\phiE$ \cite{LimmerMerletSalanne2013,Scalfi2020,Jeanmairet2022}. Inversely, constant-charge simulations impose the excess electrode charge and the electrode potential fluctuates, thus the response is the differential inverse capacitance, $\partial\avg\phi_q/\partial q$ \cite{TeeSearles2023,SitlapersadThorntonDenOtter2024}. These response relations have been studied with classical force fields and, more recently, machine-learned interatomic potentials (MLIPs) \cite{ZhuCheng2025,MathankerEtAl2026,WangEtAl2026}.  

Many such simulations use two electrodes biased against each other, so the cell response combines contributions from both interfaces. Analogous to the working-electrode focus of a three-electrode experiment, separating these contributions is essential when studying the capacitance or reactions at one interface. As a result, it is often advantageous to go to computational setups where a single electrode is biased against the bulk electrolyte. This can be achieved by, introducing explicit excess ions \cite{SakongGross2020,RossmeislSkulasonBjorketunTripkovicNorskov2008,LeFanLiCheng2020}, modifying solvent-atom charges \cite{DiesenDudzinskiReuterBukas2025}, or a continuum description of the compensating environment, e.g. implicit solvent and electrolyte models \cite{RingeHoermannOberhoferReuter2022,HeldWalter2014,JinnouchiAnderson2008,LetchworthWeaverArias2012,SundararamanSchwarz2017,MathewKolluruMulaSteinmannHennig2019,IslamKhezeliRingePlaisance2023}.  The latter method is widely used in density-functional-theory (DFT) studies of electrochemical interfaces, in particular for modern assessments of stability and reactivity at applied potential via grand-canonical DFT \cite{SundararamanGoddardArias2017,HoermannAndreussiMarzari2019,MelanderKuismaChristensenHonkala2019,KastlungerLindgrenPeterson2018,HoermannBeinlichReuter2024,KastlungerVijayChenSharmaPeterson2024,BeinlichKastlungerReuterHoermann2023,Hoermann2025GrandCanonical,OschinskiReuterHoermannKastlunger2026}.

\begin{figure}[!tbp]
\includegraphics[width=\columnwidth]
{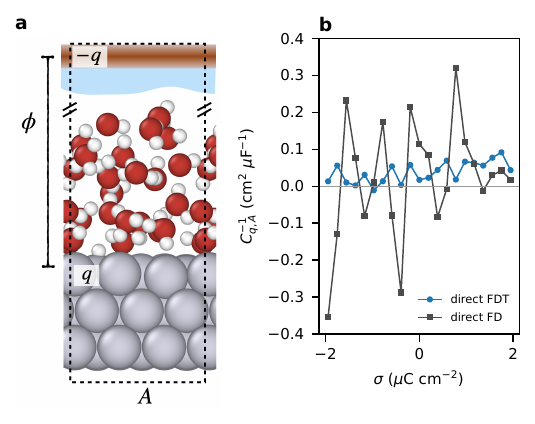}
\caption{Single-electrode setup and direct inverse-capacitance estimates for the $4\times3$ Pt(111)-water cell. (a) Setup schematic with electrode charge $q$, compensating continuum countercharge $-q$, electrode potential $\phi$, and lateral area $A$. (b) Inverse capacitance estimates from direct 
finite difference (FD) and fluctuation-dissipation theory (FDT) evaluations (see Section \ref{sec:cp_relation}) near $\sigma=0$ at 293 K.}
\label{fig:intro_q0_direct_convergence}
\end{figure}

In the present work, we use constant-charge $NVT$ molecular-dynamics simulations in a single-electrode setup to obtain both the constant-charge inverse capacitance and the constant-potential capacitance. Specifically, we study the $4\times3$ Pt(111)-water interface using the response-aware MLIP RAZOR \cite{BergmannBonnetMarzariReuterHoermann2025,BergmannReuterHoermann2026}, trained on single-electrode DFT data within an implicit environment under constant-charge boundary conditions (cf. Figure \ref{fig:intro_q0_direct_convergence}~a). As we show, the analytical relation between the partition functions \cite{TeeSearles2023,Scalfi2020} permits the derivation of constant-potential equilibrium properties from the same fixed-charge trajectories, without explicit potentiostated dynamics. For the numerical reconstruction, we combine the sampled charge states using the multistate Bennett acceptance ratio (MBAR) \cite{ShirtsChodera2008} method and thereby explicitly demonstrate a regime in which taking the reciprocal of the fixed-charge inverse capacitance does not yield the constant-potential capacitance. In particular, we observe regions of negative inverse capacitance in the constant-charge ensemble, while the capacitance remains positive throughout in the constant-potential ensemble. Our detailed theoretical analyses show that both observations are nonetheless thermodynamically consistent and relate to non-convex excess free energies and bimodal equilibrium charge distributions in the constant-potential ensemble, which can occur in finite simulation cells.

\section{Model and thermodynamic framework}
\subsection{RAZOR machine-learned interatomic potential}\label{sec:prx_model}

Machine-learned interatomic potentials (MLIPs) combine a quantum-mechanical (QM) training reference with the lower computational cost needed for long trajectories and careful statistical assessment. This is particularly useful for Pt(111)-water, where QM studies have shown that water chemisorption and electronic charge spillover strongly affect the interfacial potential and capacitance \cite{LiReuterHoermann2024,LiEggertReuterHoermann2025}. Here, we use the RAZOR MLIP, which learns a quadratic charge dependence of the constant-charge energy from QM training data \cite{BergmannBonnetMarzariReuterHoermann2025,BergmannReuterHoermann2026}. More specifically, the RAZOR fixed-charge energy has the form
\begingroup
\begin{equation}
 E(\mathbf R;q)=E_0(\mathbf R)
 +\underbrace{q\phi_0(\mathbf R)+\frac{q^2}{2\Cel}}_{\displaystyle\Delta E_q(\mathbf R)}.
 \label{eq:razor_energy}
\end{equation}
\endgroup
The zero-charge energy $E_0(\mathbf R)=E(\mathbf R;0)$ is learned by a standard MLIP. The RAZOR extension learns the relative energy change $\Delta E_q(\mathbf R)=E(\mathbf R;q)-E_0(\mathbf R)$ upon charging the same structure, through $\phi_0(\mathbf R)$ and $\Cel$.

The corresponding instantaneous potential is structure-dependent and linear in the imposed charge:

\begin{equation}
  \phi(\mathbf R;q)
  =\frac{\partial E(\mathbf R;q)}{\partial q}
  =\phi_0(\mathbf R)+\frac{q}{\Cel}.
  \label{eq:instant_phi}
\end{equation}

We note that a quadratic dependence on electrode charge similar as in eq. \ref{eq:razor_energy} is also used in classical Siepmann-Sprik and Reed-Madden (SSRM) force-field models \cite{SiepmannSprik1995,ReedLanningMadden2007,Scalfi2020,TeeSearles2023,SitlapersadThorntonDenOtter2024}, or in recent hybrid MLIP models \cite{ZhuCheng2025,WangEtAl2026}.
More details on the SSRM formulation are given in the Supplemental Material (SM) \cite{SplitSupplement}, Sec.~II
\nocite{MartinezEtAl2009Packmol,larsen2017atomic}.

The RAZOR MLIP used in the present work was developed previously \cite{BergmannReuterHoermann2026} and trained on PBE+D3 DFT data for a 3-layer, rectangular $4\times3$ Pt(111)-water cell covered with approximately 10~\AA~of water and embedded in the solvated jellium model (SJM) \cite{KastlungerLindgrenPeterson2018,HeldWalter2014} (Figure~\ref{fig:intro_q0_direct_convergence}~a). This setup biases the single electrode against the solution and provides direct access to bias-charge-dependent energies and forces learned via the RAZOR model.

Our present analysis will be performed at the identical cell geometry as in training, corresponding to a surface area of $A\simeq82.3~\text{\AA}^2$ and a static, electronic capacitance value of $\Cel\simeq0.11~e\,{\rm V}^{-1}$ ($\simeq 2.14~{\rm \mu F\,cm^{-2}}$ when area-normalized). The interface is studied at 201 charge states around zero charge conditions, spanning surface charges between approximately $-20$ and $20~\mu{\rm C\,cm^{-2}}$ at a spacing of $\Delta\sigma\simeq0.2~\mu{\rm C\,cm^{-2}}$ ( $\Delta q=0.01\,e$). At each charge, 10 independent $NVT$ trajectories are run for 200 ps with a 293 K thermostat setpoint. The first 50 ps are discarded for equilibration, leaving $10\times150~{\rm ps}=1.5~{\rm ns}$ of production sampling per charge. At a 1 fs MD timestep this amounts to $\sim 300\times10^6$ MD frames. The present analysis is based on retaining every 100th frame along the MD trajectories. More computational details are given in SM Sec.~I\,A.

Note, that the total charge $q$ is the natural thermodynamically conjugate variable to the potential. We thus retain the (extensive) charge $q$ in the statistical-mechanical expressions below. However, to permit meaningful comparisons, e.g., between cell sizes and to other computational works or experiments, we report area-normalize capacitances, indicated by subscript $A$, and present results based on area normalized surface charge densities $\sigma=q/A$ in $\mu{\rm C\,cm^{-2}}$.
Furthermore, ensemble-specific quantities will be highlighted with subscripts $q$ and $\phiE$ for constant-charge and constant-potential, respectively.

\subsection{Free energies, electrode potentials and inverse capacitances in the constant-charge ensemble}

At fixed charge $q$, the configurational partition function $Z(q)$ defines the constant-charge free energy $F(q)$:
\begingroup
\begin{equation}
\begin{aligned}
 Z(q)&=\int\dd\mathbf R\,\exp[-\beta E(\mathbf R;q)],\\
 F(q)&=-\beta^{-1}\ln Z(q).
\end{aligned}
\label{eq:general_fixed_charge_partition}
\end{equation}
\endgroup
Here $\beta=(k_{\rm B}T)^{-1}$ is the inverse thermal energy.

A constant-charge $NVT$ trajectory at imposed charge $q$ samples a potential distribution $P_q(\phi)$ with mean $\avg{\phi}_q$. The mean potential and its charge derivative are the first and second derivatives of the constant-charge free energy $F(q)$ (SM Sec.~III\,A):
\begin{equation}
  \frac{\partial F}{\partial q}=\avg{\phi}_q.
  \label{eq:naive_first_derivative}
\end{equation}
Conversely, mean potentials at a sequence of charges determine relative constant-charge free energies by thermodynamic integration,
\begin{equation}
  F(q)-F(q_0)=\int_{q_0}^{q}\dd q'\,\avg{\phi}_{q'},
  \label{eq:naive_thermodynamic_integration}
\end{equation}
while their derivative gives the (area-normalized) inverse capacitance,
\begin{equation}
  C_{q,A}^{-1}(q)=A\frac{\partial \avg{\phi}_q}{\partial q}
  =A\frac{\partial^2 F}{\partial q^2}.
  \label{eq:naive_inverse_capacitance}
\end{equation}

The average potential and the differential inverse capacitance thus probe the local slope and curvature of an underlying constant-charge free energy $F(q)$. 

\subsection{Relation to constant-potential properties}
\label{sec:cp_relation}

Constant-potential ensembles can be sampled directly using thermostatted, potentiostatted dynamics \cite{BonnetMorishitaSuginoOtani2012} or thermopotentiostat dynamics \cite{DeissenbeckEtAl2021,DeissenbeckWippermann2023}, which retain thermal electrode-charge fluctuations. However, explicit potentiostatted dynamics are not necessary for deriving equilibrium thermodynamic properties at electrified interfaces. This is because, for the classical Hamiltonians considered here, the kinetic-energy contribution to the partition function can be integrated out analytically and is identical for given system conditions (e.g., temperature, particle numbers, masses, and constraints). Differences between charge states arise only from differences in the configurational integral of the partition function. At imposed potential $\phiE$, exchanging charge with the external circuit introduces the reservoir-work term $-q\phiE$ \cite{Hoermann2025GrandCanonical}. This defines the excess free energy
\begin{equation}
 \begin{aligned}
 F^{\rm exc}(q\vert\phiE)&=F(q)-q\phiE,
  \end{aligned}
 \label{eq:cp_excess_free_energy0}
\end{equation}
which enters the Boltzmann factors in the constant-potential partition function 
\begin{equation}
 \begin{aligned}
 \Xi(\phiE)&=\int\frac{\dd q}{e}\,Z(q)\exp\!\left[\beta q\phiE\right]\\
 &=\int\frac{\dd q}{e}\,
 \exp\!\left[-\beta F^{\rm exc}(q\vert\phiE)\right].
 \end{aligned}
 \label{eq:v2_cp_partition}
\end{equation}
Here $e$ is the elementary charge and $\dd q/e$ fixes the charge-integration measure. The grand potential is
\begin{equation}
 \Omega(\phiE)=-\beta^{-1}\ln\Xi(\phiE),
 \label{eq:cp_grand_potential}
\end{equation}
Eq.~\eqref{eq:v2_cp_partition} is the single-electrode counterpart of the conjugate-ensemble transformation discussed by Tee and Searles \cite{TeeSearles2023}, with the full charge fluctuations retained as by Scalfi \emph{et al.} \cite{Scalfi2020}.
$\Omega(\phiE)$ determines the mean charge and the differential constant-potential capacitance per area through
\begin{equation}
 \begin{aligned}
 \avg q_{\phiE}&=-\frac{\partial\Omega}{\partial\phiE},\\
 C_{\phiE,A}&=\frac{1}{A}\frac{\partial\avg q_{\phiE}}{\partial\phiE}
 =-\frac{1}{A}\frac{\partial^2\Omega}{\partial\phiE^2}.
 \end{aligned}
 \label{eq:cp_response_derivatives}
\end{equation}
Thus, the constant-charge inverse capacitance probes the curvature of $F(q)$, whereas the constant-potential capacitance probes the curvature of its ensemble-transformed grand potential $\Omega(\phiE)$. Accurate relative constant-charge free energies $F(q)$ over the relevant charge range are therefore sufficient to evaluate the partition function eq. \ref{eq:v2_cp_partition} and thus determine constant-potential equilibrium properties, as demonstrated below.

\subsection{Estimates of the differential inverse capacitance}

In general, response quantities such as the (inverse) capacitance can be estimated in two ways: by finite differences (FD) of ensemble averages, or using fluctuation-dissipation theory (FDT), which relates the response to equilibrium fluctuations.
For a given discrete charge grid $\{q_i\}$, we evaluate the FD estimate of the inverse capacitance using eq.~\eqref{eq:naive_inverse_capacitance} from the mean potentials at the two nearest neighbors around a target charge $q_t$:
\begingroup
\begin{equation}
 C_{q,A,{\rm FD}}^{-1}(q_t)
 =A\frac{\avg{\phi}_{q_{t+1}}-\avg{\phi}_{q_{t-1}}}{q_{t+1}-q_{t-1}}.
 \label{eq:fd}
\end{equation}
\endgroup
Here, the mean potentials are estimated from the sampled trajectories. The FD estimate depends on both the accuracy of the mean potentials and the charge-grid spacing. 

FDT avoids the finite-difference step by expressing the local free-energy curvature through potential fluctuations at fixed charge,
\begin{equation}
  \frac{\partial^2 F}{\partial q^2} = \frac{\partial\avg{\phi}_q}{\partial q}
  =\left[\avg{\frac{\partial\phi}{\partial q}}_q
  -\beta\,\var_q(\phi)\right],
  \label{eq:naive_fdt_general}
\end{equation}
where $\var_q(\phi)=\avg{\phi^2}_q-\avg{\phi}_q^2$ can be determined from the probability distributions $P_q(\phi)$ of the potential $\phi$ at given $q$. This is the same inverse-capacitance identity as in classical constant-charge formulations \cite{TeeSearles2023,SitlapersadThorntonDenOtter2024}, with a different value, though, for the configuration-independent partial-derivative term. 
While $\avg{\frac{\partial\phi}{\partial q}}_q = 1/C_{\rm el}$ here, $\avg{\frac{\partial\phi}{\partial q}}_q = 1/C_{\rm empty}$ in the SSRM models \cite{TeeSearles2023}. Section~III\,A of the SM provides a short derivation of eq.~\eqref{eq:naive_fdt_general}.

Variances and means can exhibit different sensitivity to statistical noise from finite sampling. 
Figure~\ref{fig:intro_q0_direct_convergence}~b provides a first glimpse at tentative accuracies obtainable from direct MLIP-MD evaluations. The full-data direct FD and FDT inverse-capacitance estimates show significant charge-to-charge variation near $q=0$. As a first observation, we find that the FD-determined inverse capacitance estimates seem more noisy than the FDT ones. The FD estimate evaluates differences between two independently sampled mean potentials, so their error variances add and division by the small charge interval amplifies the resulting noise. The FDT estimates instead only use the potential variance within the same charge state. Nonetheless, they equally retain appreciable scatter around zero, making their sign difficult to resolve from the raw estimates and preventing naive capacitance estimates from simple inversion. 
Better sampling statistics are therefore needed, which we obtain here by combining the information shared across neighboring charge states.

\section{Reconstruction from fixed-charge ensembles}
\subsection{ Statistical mechanics basis for reconstruction}

Whenever a system is described by a parameter-dependent Hamiltonian, relative free energies and other properties at different parameter values can be obtained from statistical reweighting strategies \cite{Zwanzig1954,Bennett1976,ShirtsChodera2008}.  Here, we combine simulations at different imposed charges $q$ to reconstruct constant-charge properties. One natural reconstruction target is the constant-charge free energy $F(q)$ defined by the partition function in eq.~\eqref{eq:general_fixed_charge_partition}.
The normalized probability density $P_{q}$ of a configuration $\mathbf R$ in this ensemble is
\begin{equation}
  P_q(\mathbf R)=\frac{\exp\!\left[-\beta E(\mathbf R;q)\right]}{Z(q)}.
  \label{eq:general_fixed_charge_configuration_probability}
\end{equation}
\begingroup

With zero charge conditions as the reference and the charging energy $\Delta E_q(\mathbf R)=E(\mathbf R;q)-E_0(\mathbf R)$ from eq.~\eqref{eq:razor_energy}, $P_{q}$ can be rewritten as
\begin{equation*}
 P_q(\mathbf R)=
 \frac{P_0(\mathbf R)\exp[-\beta\Delta E_q(\mathbf R)]}
 {\int\dd\mathbf R'\,P_0(\mathbf R')
 \exp[-\beta\Delta E_q(\mathbf R')]}.
\end{equation*}
Inserting $P_0(\mathbf R)=\exp[-\beta E_0(\mathbf R)]/Z(0)$ shows that the denominator is $Z(q)/Z(0)$. By the definition of the free energy, this ratio equals $\exp[-\beta\Delta F_q]$, where $\Delta F_q=F(q)-F(0)$. The reweighted probability density can therefore be written as
\begin{equation}
 P_q(\mathbf R)=
 \frac{P_0(\mathbf R)\exp[-\beta\Delta E_q(\mathbf R)]}
 {\exp[-\beta\Delta F_q]}.
 \label{eq:general_configuration_reweighting}
\end{equation}
MBAR generalizes this connection to multiple bias conditions, using all sampled structures and their known energy changes to determine relative free energies \cite{ShirtsChodera2008}. Here, we combine the fixed-charge trajectories to obtain the corresponding free-energy differences and associated potential distributions. The MBAR equations and their numerical implementation are described in SM Sec.~III\,B. For the RAZOR Hamiltonian, the charging energy defined in eq.~\eqref{eq:razor_energy} depends on the configuration only through $\phi_0(\mathbf R)$. Thus, all configurations with the same $\phi_0$ receive the same reweighting factor, condensing the written form of the bias-induced changes in the potential distribution. 

Explicitly, we express the fixed-charge partition function in terms of the RAZOR energy from eq.~\eqref{eq:razor_energy} as
\begin{eqnarray}
  Z(q)&=&\int \dd\mathbf R\,\exp\!\left[-\beta\left(E_0(\mathbf R)+q\phi_0(\mathbf R)+\frac{q^2}{2\Cel}\right)\right]
  \nonumber
  \\
  &=&\int \dd\phi_0\,\mathcal{D}_0(\phi_0)
  \exp[-\beta\Delta E_q(\phi_0)],
  \label{eq:zq}
\end{eqnarray}
where we have grouped the Boltzmann weights at zero charge into
\begin{equation}
  \mathcal{D}_0(\phi_0)
  =\int \dd\mathbf R\,
  \delta[\phi_0-\phi_0(\mathbf R)]
  \exp[-\beta E_0(\mathbf R)].
  \label{eq:omega}
\end{equation}
The corresponding normalized zero-charge potential distribution is $P_0(\phi_0)=\mathcal D_0(\phi_0)/Z(0)$. This reduces the reweighting from the full configuration space $\mathbf R$ to the single potential variable $\phi_0$.
Normalizing the integrand in eq.~\eqref{eq:zq} gives the probability density at charge $q$:

\begin{equation}
  P_q(\phi_0)=
  \frac{\mathcal{D}_0(\phi_0)\exp[-\beta\Delta E_q(\phi_0)]}
  {\int \dd\phi_0'\,\mathcal{D}_0(\phi_0')
  \exp[-\beta\Delta E_q(\phi_0')]}.
  \label{eq:phi0_distribution}
\end{equation}
$P_q(\phi_0)$ directly defines the distribution of the electrode potential $\phi$ by incorporating the charge-dependent shift
\begin{equation}
  P_q(\phi)=P_q(\phi_0=\phi-q/\Cel),
  \label{eq:phi_distribution}
\end{equation}
and hence all moments of the electrode potential 
\begin{equation}
  \avg{\phi^m}_q
  =\int \dd\phi_0\,
  \left(\phi_0+\frac{q}{\Cel}\right)^m P_q(\phi_0).
  \qquad m=1,2,\ldots.
  \label{eq:potential_moments}
\end{equation}

The first moment gives $\avg{\phi}_q$, and the first and second moments together give $\var_q(\phi)$, which determines the FDT inverse capacitance through eq.~\eqref{eq:naive_fdt_general}. 

In summary, if we declare the moments of the potential distribution as our central reconstruction target we can purely focus on reconstructing the density $\mathcal{D}_0(\phi_0)$. $\mathcal{D}_0(\phi_0)$ fully determines the potential distribution at any charge $q$ through eqs.~\eqref{eq:phi0_distribution}--\eqref{eq:potential_moments}, and as we will show below, also directly defines a range of constant-potential properties, e.g., the capacitance.

Here, we estimate $\mathcal{D}_0(\phi_0)$ via MBAR (SM Sec.~III\,B).

\endgroup

\subsection{Constant-potential capacitance from fixed-charge reconstructions}
\label{sec:cp_reconstruction}

Eq. \ref{eq:v2_cp_partition} provides direct access to the constant-potential charge distribution
\begin{equation}
 P_{\phiE}(q)=\frac{\exp\!\left[-\beta F^{\rm exc}(q\vert\phiE) \right]}
 {\int\dd q'\,\exp\!\left[-\beta F^{\rm exc}(q'\vert\phiE)\right]} 
 \label{eq:v2_cp_charge_distribution}
\end{equation}
which can be evaluated, in principle, from the reconstructed $F(q)$. Its mean and variance determine the mean charge and the capacitance through the constant-potential FDT relation \cite{Scalfi2020,TeeSearles2023}
\begin{equation}
 \begin{aligned} \frac{\partial\avg q_{\phiE}}{\partial\phiE}&=\beta\var_{\phiE}(q), \end{aligned}
 \label{eq:cp_identity}
\end{equation}
with $C_{\phiE,A}=\beta\var_{\phiE}(q)/A$ (see SM Sec.~IV\,B for a short derivation).

\begingroup

For the RAZOR Hamiltonian with positive, configuration-independent $\Cel$, the quadratic charge dependence in $\Delta E_q$ allows the charge integral in the constant-potential partition function eq.\eqref{eq:v2_cp_partition} -- the denominator in eq.~\eqref{eq:v2_cp_charge_distribution} -- to be evaluated analytically (SM Sec.~IV\,A) to
\begin{equation}
 \begin{aligned}
 \Xi(\phiE)&=\frac{1}{e}\sqrt{\frac{2\pi\Cel}{\beta}}\\
 &\quad\times\int\dd\phi_0\,\mathcal D_0(\phi_0)
 \exp\!\left[\beta\Cel(\phiE-\phi_0)^2/2\right].
 \end{aligned}
 \label{eq:v2_cp_analytic}
\end{equation}
The constant-potential probability to observe a given $\phi_0$ -- the analogue to eq.~\eqref{eq:phi0_distribution} -- is thus given by
\begin{equation}
 \pi_{\phiE}(\phi_0)=
 \frac{\mathcal D_0(\phi_0)\exp\!\left[\beta\Cel(\phiE-\phi_0)^2/2\right]}
 {\int\dd\phi_0'\,\mathcal D_0(\phi_0')\exp\!\left[\beta\Cel(\phiE-\phi_0')^2/2\right]} . 
 \label{eq:v2_cp_structural_distribution}
\end{equation}
The full equilibrium charge distribution $P_{\phiE}(q)$ can be derived via convolution with the charge distribution $P_{\phiE}(q\mid\phi_0)$ that each structure with given $\phi_0(\mathbf R)=\phi_0$ samples in the constant-potential ensemble via
\begin{equation}
 P_{\phiE}(q)=\int\dd\phi_0\,\pi_{\phiE}(\phi_0)P_{\phiE}(q\mid\phi_0).
 \label{eq:cp_charge_gaussian_mixture}
\end{equation}

$P_{\phiE}(q\mid\phi_0)$ derives from the fluctuating charge of the interface in the constant-potential ensemble which is also existent for a single, fixed structure, at a fixed externally applied potential $\phiE$. In principle, this charge distribution $P_{\phiE}(q\mid\mathbf R)\propto \exp\left[-\beta(E(q;\mathbf R)-q\phiE)\right]$ could show very complex behavior. However, in the RAZOR model, with structure-independent $\Cel$ (cf. eq.~\eqref{eq:razor_energy}), it is a simple Gaussian and the structural dependence enters only through $\phi_0=\phi_0(\mathbf R)$ (SM Sec.~IV\,A):

\begingroup
\begin{equation}
 \begin{aligned}
 P_{\phiE}(q\mid\mathbf R)
 &=P_{\phiE}(q\mid\phi_0(\mathbf R)) = P_{\phiE}(q\mid\phi_0)\\
 &=\sqrt{\frac{\beta}{2\pi\Cel}}\\
 &\quad\times\exp\!\left[-\frac{\beta[q-\Cel(\phiE-\phi_0(\mathbf R))]^2}{2\Cel}\right].
 \end{aligned}
 \label{eq:cp_conditional_charge_density}
\end{equation}
\endgroup
Averaging these conditional densities over the structural distribution gives the full ensemble charge distribution in Eq.~\eqref{eq:cp_charge_gaussian_mixture}.
Mean and variance of $P_{\phiE}(q)$ can be evaluated explicitly and the resulting expressions only depend on $\pi_{\phiE}(\phi_0)$ which only necessitates knowledge of $\mathcal D_0(\phi_0)$ (cf. eq. \eqref{eq:v2_cp_structural_distribution}). 
As derived in SM Sec.~IV\,B, the mean charge is then given by
\begin{equation}
 \avg q_{\phiE}=\Cel\bigl(\phiE-\avg{\phi_0}_{\phiE}\bigr),
 \label{eq:v2_cp_analytic_response}
\end{equation}
and, using eq.~\eqref{eq:cp_identity}, the constant-potential capacitance by
\begin{equation}
 C_{\phiE,A}=\frac{\Cel}{A}\left[1+\beta\Cel\var_{\phiE}(\phi_0)\right].
 \label{eq:cp_dimless}
\end{equation}

For comparison, the fixed-charge fluctuation identity in eq.~\eqref{eq:naive_fdt_general} reads
\begin{equation}
 C_{q,A}^{-1}=\frac{A}{\Cel}\left[1-\beta\Cel\var_q(\phi_0)\right].
 \label{eq:cc_dimless}
\end{equation}

Hence, once $\mathcal{D}_0(\phi_0)$ is reconstructed, the constant-charge and constant-potential distributions $P_q(\phi_0)$ and $\pi_{\phiE}(\phi_0)$ are known and their variances determine the constant-charge inverse capacitance and the constant-potential capacitance through eqs.~\eqref{eq:cc_dimless} and \eqref{eq:cp_dimless}, respectively. This equilibrium ensemble transformation requires no explicit constant-potential simulation with a potentiostat.

As an additional remark, we draw attention to the charge distribution in eq. \ref{eq:cp_conditional_charge_density}
that each structure samples in the variable-charge, constant-potential ensemble. Note that $P_{\phiE}(q\mid\phi_0= \phi_0(\mathbf R))$ is a normalized Gaussian with a mean that is identical to the charge at its maximum $q_{\max}(\mathbf R)=\Cel(\phiE-\phi_0(\mathbf R))$ and variance $\Cel/\beta$. Prevalent constant-potential analyses, e.g. in grand-canonical DFT (gcDFT) codes \cite{SundararamanGoddardArias2017,HoermannAndreussiMarzari2019,MelanderKuismaChristensenHonkala2019} and MLIPs trained on gcDFT energies and forces \cite{ChenEtAl2023GrandCanonicalLearning,TianEtAl2025PotentialWaterDynamics,BianchiEtAl2026TRECI,ChenEtAl2025GrandCanonicalEquivariant}, do not explicitly sample fluctuations of $q$ at fixed structure, but evaluate energetics and forces only at $q_{\max}(\mathbf R)$ -- the charge where the system-intrinsic potential is identical with the externally applied potential ($\phi(q_{\max}) = \phi_0 + q_{\max}/\Cel = \phiE$). 
However, if $\Cel$ is positive and configuration-independent, as in the RAZOR model (and equally in SSRM models at fixed electrode geometry), the charge-integral over $q$ merely yields a common constant prefactor in the partition function (cf. eq. \eqref{eq:v2_cp_analytic}). Under these conditions, structural probabilities and potential derivatives of the grand potential remain identical, whether the $q$ variation around $q_{\max}$ is explicitly considered or not. At the same time, the charge-fluctuations around $q_{\max}$ directly affect the charge distribution in eq.~\eqref{eq:cp_charge_gaussian_mixture}. While the mean charge remains unaffected, the variance increases relative to using the variance in $q_{\max}$ alone. Indeed, the additive contribution $\Cel/A$ in eq.~\eqref{eq:cp_dimless} comes from the variance $\Cel/\beta$ of the $P_{\phiE}(q\mid\phi_0)$ distribution. Hence, a variance (capacitance) estimate based on only the variance of $q_{\max}$ omits this contribution, which was previously highlighted and demonstrated by Scalfi et al. \cite{Scalfi2020} for the SSRM model. 

In general, if $\Cel$ depends on the structure, charge integrals become structure-dependent and relative structural probabilities will be different for fluctuating $q$ or $q_{\max}$-only ensembles.

\endgroup

\FloatBarrier
\section{Results and discussion}
\subsection{Constant-charge and constant-potential responses}
\begin{figure*}[!t]
\includegraphics[width=\textwidth]{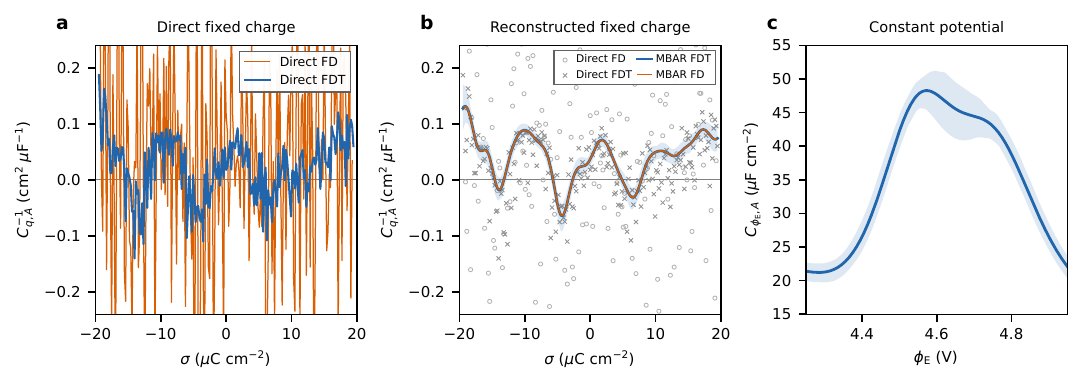}
\caption{Direct and reconstructed responses of the $4\times3$ Pt(111)-water cell at 293 K, obtained from the same fixed-charge production trajectories. (a) Direct FD and FDT inverse-capacitance estimates over the full sampled charge range and evaluated on the sampled charge grid with $\Delta q=0.01e$. (b) Inverse capacitance reconstructed with MBAR: FD and FDT agree closely, and the FDT bootstrap band resolves (at least) two negative-curvature intervals. Direct FD and FDT estimates from panel a are plotted as grey open circles and crosses for comparison. (c) Reconstructed constant-potential capacitance versus imposed potential. Bands in b and c give pointwise 95\% intervals from 100 whole-trajectory bootstrap refits (SM Sec.~\mbox{V}, Table~\mbox{S1}, and Fig.~\mbox{S2}).}
\label{fig:letter_inverse}
\end{figure*}

Figure~\ref{fig:letter_inverse} follows the analysis from direct fixed-charge estimates to reconstructed constant-charge and constant-potential responses. Panel a extends the direct FD-FDT comparison in Figure~\ref{fig:intro_q0_direct_convergence}~b to the full sampled charge range. Despite probing the same equilibrium derivative, the direct estimates disagree and fluctuate strongly from one charge state to the next. The scatter is particularly pronounced for FD, where differences between independently sampled mean potentials are amplified by division by the small charge interval. In contrast, the FDT estimates are less noisy and clearly point towards regions with negative inverse capacitance. Less dense charge grids and the predominant reliance on (noisy) FD capacitance estimates are likely the reason why negative inverse capacitances in Pt(111)-water simulations have not been reported before. 
At the same time, negative fixed-charge responses associated with nonmonotonic potential--charge relations have been reported for other systems, e.g. for coarse-grained electrolyte simulations with a fixed, uniform surface charge density \cite{StenbergVoWoodwardForsman2023}, and for biased Ag-electrolyte interfaces studied with DFT in classical explicit solvents (DFT-CES) \cite{ShinEtAl2022,KimEtAl2026}. In the latter studies, this behavior was interpreted in terms of interfacial structural phase transitions.

In order to resolve with statistical certainty, that Pt(111) yields negative inverse capacitance regions for the present computational setup and to establish how a constant-potential capacitance looks in this case, we leverage above introduced reweighting and reconstruction methods. For the numerical evaluation, we use PyMBAR \mbox{\cite{ShirtsChodera2008}} to combine all sampled charge states, retaining each selected frame individually ($\approx 3\times10^6$). The fitted weights determine the relative partition functions and the fixed-charge and constant-potential moments via the reconstructed $\mathcal{D}_0(\phi_0)$ (SM Secs.~\mbox{III\,B} and~\mbox{IV\,C}). For both ensemble responses, pointwise 95\% confidence intervals are evaluated from bootstrapping and  assessments with reduced trajectory lengths or trajectory counts (SM Sec.~\mbox{V}, Table~\mbox{S1}, and Fig.~\mbox{S2}).

As shown in Figure~\ref{fig:letter_inverse}~b, the reconstructed FD and FDT inverse capacitances now agree closely, with a root-mean-square difference of $1.9\times10^{-4}~{\rm cm^2\,\mu F^{-1}}$ and a maximum absolute difference of $5.8\times10^{-4}~{\rm cm^2\,\mu F^{-1}}$. The reduced scatter, together with the restored FD-FDT consistency on the same sampled grid, resolves the oscillatory fixed-charge response and provides clear evidence that the differential inverse capacitance becomes actually negative over several charge intervals (Figure~\mbox{\ref{fig:letter_inverse}}~b).

In contrast, the constant-potential capacitance reconstructed from the same data remains positive, with a broad peak of approximately $48~\mu{\rm F\,cm^{-2}}$ near $4.58~{\rm V}$ (Figure~\mbox{\ref{fig:letter_inverse}}~c). The existence of a capacitance maximum near the PZC at Pt(111) has been confirmed both experimentally \mbox{\cite{PajkossyKolb2001,PajkossyKolb2003}}, and through first-principles simulations \mbox{\cite{BouzidPasquarello2018,LeFanLiCheng2020,LiReuterHoermann2024}}.

\subsection{Interpreting the ensemble dependence}
\begin{figure*}[!t]
\includegraphics[width=\textwidth]
{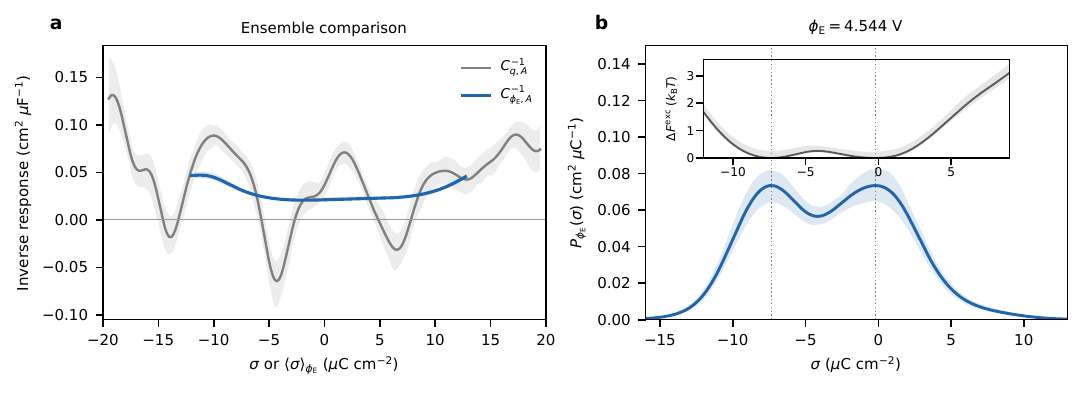}
\caption{Interpretation of the ensemble-dependent responses at 293 K. (a) Fixed-charge inverse capacitance and reciprocal constant-potential capacitance, plotted against $\sigma$ and $\avg\sigma_{\phiE}$, respectively. Constant-potential intervals are evaluated at fixed mean surface-charge density over the common bootstrap range. (b) Surface-charge probability density $P_{\phiE}(\sigma)$ at $\phiE\simeq4.544$ V. The inset shows $\Delta F^{\rm exc}=F(q)-q\phiE-\min_q[F(q)-q\phiE]$, plotted against $\sigma=q/A$; dotted lines mark its two minima. The double well gives the bimodal charge distribution. Shading gives pointwise 95\% intervals from the same 100 whole-trajectory bootstrap refits, including the inset.}
\label{fig:letter_ensembles}
\end{figure*}

Figure~\ref{fig:letter_ensembles}~a makes the differences between both ensemble responses observed in the present work explicit: the fixed-charge inverse capacitance oscillates and becomes negative, whereas the reciprocal constant-potential capacitance plotted as a function of the observed constant-potential mean charge $\langle\sigma\rangle_{\phiE}$ remains positive.

The difference between the two responses is thermodynamically consistent, as they are defined in different ensembles and obey different ensemble-specific fluctuation identities, eqs.~\eqref{eq:cc_dimless} and \eqref{eq:cp_dimless}. These equations show that the two responses differ by the sign of the fluctuation term, which is in addition evaluated in different distributions, $P_q(\phi_0)$ and $\pi_{\phiE}(\phi_0)$, respectively. Considering the minus sign in eq.~\eqref{eq:cc_dimless} and the necessary inversion of the constant-charge response, larger $\phi_0$ fluctuations in general yield larger capacitances. However, the fixed-charge inverse capacitance can cross zero and become negative for sufficiently large fluctuations. Positive inverse response is only given for $\lambda_q<1$, where $\lambda_q=\beta\Cel\var_q(\phi_0)$ is a dimensionless fluctuation parameter. This behavior is in contrast to the constant-potential capacitance which is always positive and always enhanced by larger constant-potential variances of $\phi_0$ (cf. eq. \eqref{eq:cp_dimless}).

At first glance, our present results seem inconsistent with earlier works which establish reciprocal identity relations under specific conditions. Tee and Searles \cite{TeeSearles2023} study the reciprocal response relation assuming a single, sharply peaked equilibrium charge distribution which is consistent with a single minimum of the excess free energy $F^{\rm exc}(q\vert\phiE)$ in the variable $q$. Similarly, Beinlich \emph{et al.} \cite{BeinlichARXIV} relate the constant-charge and constant-potential responses in quasi-static simulations for a single minimum of the potential-energy surface. Both works rigorously show that the second-order responses in both ensembles are identically related via inversion.

The apparent contradiction to the present results derives from the fact that the inherently made assumptions in both works do not hold in the present system. In particular, its constant-potential properties are not dominated by a single (excess free) energy minum or equivalently a sharply peaked charge distribution. 

Instead, the reconstructed excess free energy $F^{\rm exc}(q\vert\phiE)$ develops two local minima at suitable imposed potentials, giving a bimodal constant-potential charge distribution $P_{\phiE}(q)$ (eq.~\ref{eq:v2_cp_charge_distribution}). The existence of multiple local minima in $F^{\rm exc}(q\vert\phiE)$ derive from the nonconvex regions of $F(q)$ (and thus $F^{\rm exc}(q\vert\phiE)$) as characterized by negative fixed-charge inverse capacitance regimes from Figure~\ref{fig:letter_inverse}~b. For example, at $\phiE\simeq4.544~{\rm V}$, $F^{\rm exc}$ exhibits two equally deep local minima (Figure~\ref{fig:letter_ensembles}~b, inset) and thus induces the bimodal surface-charge distribution plotted in the same panel. The two peaks are broad, with appreciable probability between them and across the charge region where the constant-charge inverse capacitance is negative. The two ensembles therefore sample different structural distributions: one at fixed $q$, the other across a range of charges. Hence, their responses are not related by simple inversion in this regime.
These results establish the ensemble dependence of the charging response for the finite simulation cell considered here. The resolved negative fixed-charge curvature should therefore not be taken as evidence for a negative macroscopic interfacial capacitance. Determining how this behavior evolves with lateral cell size requires a separate finite-size analysis, beyond the scope of the present work.

\FloatBarrier
\section{Conclusions}
In the present work, we introduce a reconstruction method that allows both constant-charge and constant-potential equilibrium properties to be derived from fixed-charge atomistic simulations. Its broader implication is that the electrical boundary condition used to generate a trajectory need not restrict which equilibrium response can be extracted from it. A consistent reconstruction of the relative statistical weights allows both ensembles to be assessed from a common atomistic description, without requiring explicit simulation in separate ensembles, consistent with previous according demonstrations in quasi-stastic DFT simulations \cite{BeinlichKastlungerReuterHoermann2023}.

At the same time, use of the correct ensemble statistics is important as properties can be ensemble-dependent \cite{TeeSearles2023}, in particular for finite-sized systems, as we demonstrate here for the Pt(111)-water capacitance. Negative fixed-charge inverse capacitances, which have been observed before \cite{StenbergVoWoodwardForsman2023,ShinEtAl2022,KimEtAl2026}, can coexist with a positive constant-potential capacitance and simple inversion cannot map these responses into each other. This behavior is consistent with the different fluctuation identities that govern the two ensembles, and is explained by the existence of multiple local minima of the excess free energy and bimodal charge-distributions in the constant-potential ensemble. 

The reconstruction developed here provides a basis for systematic cell-size studies, allowing the evolution of the fixed-charge curvature and the relation between the two ensemble responses to be quantified. Such studies would help connect atomistic capacitance predictions with measurements under controlled electrode potential.

\section*{Data Availability}
Data will be made available upon reasonable request, and will be published upon acceptance.

\begin{acknowledgments}
We acknowledge the German Research Foundation for funding via the DFG Cluster of Excellence e-conversion EXC 2089/1 and the Max Planck Computing and Data Facility (MPCDF) for providing computational resources.
\end{acknowledgments}

\bibliography{refs}

\begin{thebibliography}{55}%
\makeatletter
\providecommand \@ifxundefined [1]{%
 \@ifx{#1\undefined}
}%
\providecommand \@ifnum [1]{%
 \ifnum #1\expandafter \@firstoftwo
 \else \expandafter \@secondoftwo
 \fi
}%
\providecommand \@ifx [1]{%
 \ifx #1\expandafter \@firstoftwo
 \else \expandafter \@secondoftwo
 \fi
}%
\providecommand \natexlab [1]{#1}%
\providecommand \enquote  [1]{``#1''}%
\providecommand \bibnamefont  [1]{#1}%
\providecommand \bibfnamefont [1]{#1}%
\providecommand \citenamefont [1]{#1}%
\providecommand \href@noop [0]{\@secondoftwo}%
\providecommand \href [0]{\begingroup \@sanitize@url \@href}%
\providecommand \@href[1]{\@@startlink{#1}\@@href}%
\providecommand \@@href[1]{\endgroup#1\@@endlink}%
\providecommand \@sanitize@url [0]{\catcode `\\12\catcode `\$12\catcode
  `\&12\catcode `\#12\catcode `\^12\catcode `\_12\catcode `\%12\relax}%
\providecommand \@@startlink[1]{}%
\providecommand \@@endlink[0]{}%
\providecommand \url  [0]{\begingroup\@sanitize@url \@url }%
\providecommand \@url [1]{\endgroup\@href {#1}{\urlprefix }}%
\providecommand \urlprefix  [0]{URL }%
\providecommand \Eprint [0]{\href }%
\providecommand \doibase [0]{https://doi.org/}%
\providecommand \selectlanguage [0]{\@gobble}%
\providecommand \bibinfo  [0]{\@secondoftwo}%
\providecommand \bibfield  [0]{\@secondoftwo}%
\providecommand \translation [1]{[#1]}%
\providecommand \BibitemOpen [0]{}%
\providecommand \bibitemStop [0]{}%
\providecommand \bibitemNoStop [0]{.\EOS\space}%
\providecommand \EOS [0]{\spacefactor3000\relax}%
\providecommand \BibitemShut  [1]{\csname bibitem#1\endcsname}%
\let\auto@bib@innerbib\@empty
\bibitem [{\citenamefont {Todorova}\ \emph {et~al.}(2026)\citenamefont
  {Todorova}, \citenamefont {Wippermann},\ and\ \citenamefont
  {Neugebauer}}]{TodorovaWippermannNeugebauer2026}%
  \BibitemOpen
  \bibfield  {author} {\bibinfo {author} {\bibfnamefont {M.}~\bibnamefont
  {Todorova}}, \bibinfo {author} {\bibfnamefont {S.}~\bibnamefont
  {Wippermann}},\ and\ \bibinfo {author} {\bibfnamefont {J.}~\bibnamefont
  {Neugebauer}},\ }\bibfield  {title} {\bibinfo {title} {{First-principles
  approaches and concepts to simulate electrochemical interfaces}},\ }\href
  {https://doi.org/10.1038/s41570-025-00792-6} {\bibfield  {journal} {\bibinfo
  {journal} {Nature Reviews Chemistry}\ }\textbf {\bibinfo {volume} {10}},\
  \bibinfo {pages} {133} (\bibinfo {year} {2026})}\BibitemShut {NoStop}%
\bibitem [{\citenamefont {Limmer}\ \emph {et~al.}(2013)\citenamefont {Limmer},
  \citenamefont {Merlet}, \citenamefont {Salanne}, \citenamefont {Chandler},
  \citenamefont {Madden}, \citenamefont {van Roij},\ and\ \citenamefont
  {Rotenberg}}]{LimmerMerletSalanne2013}%
  \BibitemOpen
  \bibfield  {author} {\bibinfo {author} {\bibfnamefont {D.~T.}\ \bibnamefont
  {Limmer}}, \bibinfo {author} {\bibfnamefont {C.}~\bibnamefont {Merlet}},
  \bibinfo {author} {\bibfnamefont {M.}~\bibnamefont {Salanne}}, \bibinfo
  {author} {\bibfnamefont {D.}~\bibnamefont {Chandler}}, \bibinfo {author}
  {\bibfnamefont {P.~A.}\ \bibnamefont {Madden}}, \bibinfo {author}
  {\bibfnamefont {R.}~\bibnamefont {van Roij}},\ and\ \bibinfo {author}
  {\bibfnamefont {B.}~\bibnamefont {Rotenberg}},\ }\bibfield  {title} {\bibinfo
  {title} {{Charge Fluctuations in Nanoscale Capacitors}},\ }\href
  {https://doi.org/10.1103/PhysRevLett.111.106102} {\bibfield  {journal}
  {\bibinfo  {journal} {Physical Review Letters}\ }\textbf {\bibinfo {volume}
  {111}},\ \bibinfo {pages} {106102} (\bibinfo {year} {2013})}\BibitemShut
  {NoStop}%
\bibitem [{\citenamefont {Scalfi}\ \emph {et~al.}(2020)\citenamefont {Scalfi},
  \citenamefont {Limmer}, \citenamefont {Coretti}, \citenamefont {Bonella},
  \citenamefont {Madden}, \citenamefont {Salanne},\ and\ \citenamefont
  {Rotenberg}}]{Scalfi2020}%
  \BibitemOpen
  \bibfield  {author} {\bibinfo {author} {\bibfnamefont {L.}~\bibnamefont
  {Scalfi}}, \bibinfo {author} {\bibfnamefont {D.~T.}\ \bibnamefont {Limmer}},
  \bibinfo {author} {\bibfnamefont {A.}~\bibnamefont {Coretti}}, \bibinfo
  {author} {\bibfnamefont {S.}~\bibnamefont {Bonella}}, \bibinfo {author}
  {\bibfnamefont {P.~A.}\ \bibnamefont {Madden}}, \bibinfo {author}
  {\bibfnamefont {M.}~\bibnamefont {Salanne}},\ and\ \bibinfo {author}
  {\bibfnamefont {B.}~\bibnamefont {Rotenberg}},\ }\bibfield  {title} {\bibinfo
  {title} {{Charge fluctuations from molecular simulations in the
  constant-potential ensemble}},\ }\href {https://doi.org/10.1039/C9CP06285H}
  {\bibfield  {journal} {\bibinfo  {journal} {Physical Chemistry Chemical
  Physics}\ }\textbf {\bibinfo {volume} {22}},\ \bibinfo {pages} {10480}
  (\bibinfo {year} {2020})}\BibitemShut {NoStop}%
\bibitem [{\citenamefont {Jeanmairet}\ \emph {et~al.}(2022)\citenamefont
  {Jeanmairet}, \citenamefont {Rotenberg},\ and\ \citenamefont
  {Salanne}}]{Jeanmairet2022}%
  \BibitemOpen
  \bibfield  {author} {\bibinfo {author} {\bibfnamefont {G.}~\bibnamefont
  {Jeanmairet}}, \bibinfo {author} {\bibfnamefont {B.}~\bibnamefont
  {Rotenberg}},\ and\ \bibinfo {author} {\bibfnamefont {M.}~\bibnamefont
  {Salanne}},\ }\bibfield  {title} {\bibinfo {title} {{Microscopic Simulations
  of Electrochemical Double-Layer Capacitors}},\ }\href
  {https://doi.org/10.1021/acs.chemrev.1c00925} {\bibfield  {journal} {\bibinfo
   {journal} {Chemical Reviews}\ }\textbf {\bibinfo {volume} {122}},\ \bibinfo
  {pages} {10860} (\bibinfo {year} {2022})}\BibitemShut {NoStop}%
\bibitem [{\citenamefont {Tee}\ and\ \citenamefont
  {Searles}(2023)}]{TeeSearles2023}%
  \BibitemOpen
  \bibfield  {author} {\bibinfo {author} {\bibfnamefont {S.~R.}\ \bibnamefont
  {Tee}}\ and\ \bibinfo {author} {\bibfnamefont {D.~J.}\ \bibnamefont
  {Searles}},\ }\bibfield  {title} {\bibinfo {title} {{Constant Potential and
  Constrained Charge Ensembles for Simulations of Conductive Electrodes}},\
  }\href {https://doi.org/10.1021/acs.jctc.3c00153} {\bibfield  {journal}
  {\bibinfo  {journal} {Journal of Chemical Theory and Computation}\ }\textbf
  {\bibinfo {volume} {19}},\ \bibinfo {pages} {2758} (\bibinfo {year}
  {2023})}\BibitemShut {NoStop}%
\bibitem [{\citenamefont {Sitlapersad}\ \emph {et~al.}(2024)\citenamefont
  {Sitlapersad}, \citenamefont {Thornton},\ and\ \citenamefont {den
  Otter}}]{SitlapersadThorntonDenOtter2024}%
  \BibitemOpen
  \bibfield  {author} {\bibinfo {author} {\bibfnamefont {R.~S.}\ \bibnamefont
  {Sitlapersad}}, \bibinfo {author} {\bibfnamefont {A.~R.}\ \bibnamefont
  {Thornton}},\ and\ \bibinfo {author} {\bibfnamefont {W.~K.}\ \bibnamefont
  {den Otter}},\ }\bibfield  {title} {\bibinfo {title} {{Charging and
  discharging a supercapacitor in molecular simulations}},\ }\href
  {https://doi.org/10.1063/5.0177103} {\bibfield  {journal} {\bibinfo
  {journal} {Journal of Chemical Physics}\ }\textbf {\bibinfo {volume} {160}},\
  \bibinfo {pages} {044111} (\bibinfo {year} {2024})}\BibitemShut {NoStop}%
\bibitem [{\citenamefont {Zhu}\ and\ \citenamefont
  {Cheng}(2025)}]{ZhuCheng2025}%
  \BibitemOpen
  \bibfield  {author} {\bibinfo {author} {\bibfnamefont {J.-X.}\ \bibnamefont
  {Zhu}}\ and\ \bibinfo {author} {\bibfnamefont {J.}~\bibnamefont {Cheng}},\
  }\bibfield  {title} {\bibinfo {title} {{Machine Learning Potential for
  Electrochemical Interfaces with Hybrid Representation of Dielectric
  Response}},\ }\href {https://doi.org/10.1103/48ct-3jxm} {\bibfield  {journal}
  {\bibinfo  {journal} {Physical Review Letters}\ }\textbf {\bibinfo {volume}
  {135}},\ \bibinfo {pages} {018003} (\bibinfo {year} {2025})}\BibitemShut
  {NoStop}%
\bibitem [{\citenamefont {Mathanker}\ \emph {et~al.}(2026)\citenamefont
  {Mathanker}, \citenamefont {Guo}, \citenamefont {Goldsmith}, \citenamefont
  {Varley},\ and\ \citenamefont {Govindarajan}}]{MathankerEtAl2026}%
  \BibitemOpen
  \bibfield  {author} {\bibinfo {author} {\bibfnamefont {A.}~\bibnamefont
  {Mathanker}}, \bibinfo {author} {\bibfnamefont {J.}~\bibnamefont {Guo}},
  \bibinfo {author} {\bibfnamefont {B.~R.}\ \bibnamefont {Goldsmith}}, \bibinfo
  {author} {\bibfnamefont {J.~B.}\ \bibnamefont {Varley}},\ and\ \bibinfo
  {author} {\bibfnamefont {N.}~\bibnamefont {Govindarajan}},\ }\bibfield
  {title} {\bibinfo {title} {{Estimating Potential-Dependent Physicochemical
  Properties at Metal--Electrolyte Interfaces Using Machine Learning
  Interatomic Potentials}},\ }\href
  {https://doi.org/10.1021/acselectrochem.5c00540} {\bibfield  {journal}
  {\bibinfo  {journal} {ACS Electrochemistry}\ }\textbf {\bibinfo {volume}
  {2}},\ \bibinfo {pages} {1176} (\bibinfo {year} {2026})}\BibitemShut
  {NoStop}%
\bibitem [{\citenamefont {Wang}\ \emph {et~al.}(2026)\citenamefont {Wang},
  \citenamefont {Chen}, \citenamefont {Zeng}, \citenamefont {Stein},
  \citenamefont {Lim},\ and\ \citenamefont {Cheng}}]{WangEtAl2026}%
  \BibitemOpen
  \bibfield  {author} {\bibinfo {author} {\bibfnamefont {X.}~\bibnamefont
  {Wang}}, \bibinfo {author} {\bibfnamefont {J.}~\bibnamefont {Chen}}, \bibinfo
  {author} {\bibfnamefont {Z.}~\bibnamefont {Zeng}}, \bibinfo {author}
  {\bibfnamefont {F.}~\bibnamefont {Stein}}, \bibinfo {author} {\bibfnamefont
  {J.}~\bibnamefont {Lim}},\ and\ \bibinfo {author} {\bibfnamefont
  {B.}~\bibnamefont {Cheng}},\ }\bibfield  {title} {\bibinfo {title}
  {{Ion-modulated structure, proton transfer, and capacitance in the {Pt-water}
  electric double layer}},\ }\bibfield  {journal} {\bibinfo  {journal} {npj
  Computational Materials}\ }\href {https://doi.org/10.1038/s41524-026-02230-7}
  {10.1038/s41524-026-02230-7} (\bibinfo {year} {2026}),\ \bibinfo {note}
  {published online 14 July 2026, article in press}\BibitemShut {NoStop}%
\bibitem [{\citenamefont {Sakong}\ and\ \citenamefont
  {Gro{\ss}}(2020)}]{SakongGross2020}%
  \BibitemOpen
  \bibfield  {author} {\bibinfo {author} {\bibfnamefont {S.}~\bibnamefont
  {Sakong}}\ and\ \bibinfo {author} {\bibfnamefont {A.}~\bibnamefont
  {Gro{\ss}}},\ }\bibfield  {title} {\bibinfo {title} {{Water structures on a
  {Pt(111)} electrode from ab initio molecular dynamic simulations for a
  variety of electrochemical conditions}},\ }\href
  {https://doi.org/10.1039/C9CP06584A} {\bibfield  {journal} {\bibinfo
  {journal} {Physical Chemistry Chemical Physics}\ }\textbf {\bibinfo {volume}
  {22}},\ \bibinfo {pages} {10431} (\bibinfo {year} {2020})}\BibitemShut
  {NoStop}%
\bibitem [{\citenamefont {Rossmeisl}\ \emph {et~al.}(2008)\citenamefont
  {Rossmeisl}, \citenamefont {Sk{\'u}lason}, \citenamefont {Bj{\"o}rketun},
  \citenamefont {Tripkovic},\ and\ \citenamefont
  {N{\o}rskov}}]{RossmeislSkulasonBjorketunTripkovicNorskov2008}%
  \BibitemOpen
  \bibfield  {author} {\bibinfo {author} {\bibfnamefont {J.}~\bibnamefont
  {Rossmeisl}}, \bibinfo {author} {\bibfnamefont {E.}~\bibnamefont
  {Sk{\'u}lason}}, \bibinfo {author} {\bibfnamefont {M.~E.}\ \bibnamefont
  {Bj{\"o}rketun}}, \bibinfo {author} {\bibfnamefont {V.}~\bibnamefont
  {Tripkovic}},\ and\ \bibinfo {author} {\bibfnamefont {J.~K.}\ \bibnamefont
  {N{\o}rskov}},\ }\bibfield  {title} {\bibinfo {title} {{Modeling the
  electrified solid--liquid interface}},\ }\href
  {https://doi.org/10.1016/j.cplett.2008.10.024} {\bibfield  {journal}
  {\bibinfo  {journal} {Chemical Physics Letters}\ }\textbf {\bibinfo {volume}
  {466}},\ \bibinfo {pages} {68} (\bibinfo {year} {2008})}\BibitemShut
  {NoStop}%
\bibitem [{\citenamefont {Le}\ \emph {et~al.}(2020)\citenamefont {Le},
  \citenamefont {Fan}, \citenamefont {Li},\ and\ \citenamefont
  {Cheng}}]{LeFanLiCheng2020}%
  \BibitemOpen
  \bibfield  {author} {\bibinfo {author} {\bibfnamefont {J.-B.}\ \bibnamefont
  {Le}}, \bibinfo {author} {\bibfnamefont {Q.-Y.}\ \bibnamefont {Fan}},
  \bibinfo {author} {\bibfnamefont {J.-Q.}\ \bibnamefont {Li}},\ and\ \bibinfo
  {author} {\bibfnamefont {J.}~\bibnamefont {Cheng}},\ }\bibfield  {title}
  {\bibinfo {title} {{Molecular Origin of Negative Component of Helmholtz
  Capacitance at Electrified Pt(111)/Water Interface}},\ }\href
  {https://doi.org/10.1126/sciadv.abb1219} {\bibfield  {journal} {\bibinfo
  {journal} {Science Advances}\ }\textbf {\bibinfo {volume} {6}},\ \bibinfo
  {pages} {eabb1219} (\bibinfo {year} {2020})}\BibitemShut {NoStop}%
\bibitem [{\citenamefont {Diesen}\ \emph {et~al.}(2025)\citenamefont {Diesen},
  \citenamefont {Dudzinski}, \citenamefont {Reuter},\ and\ \citenamefont
  {Bukas}}]{DiesenDudzinskiReuterBukas2025}%
  \BibitemOpen
  \bibfield  {author} {\bibinfo {author} {\bibfnamefont {E.}~\bibnamefont
  {Diesen}}, \bibinfo {author} {\bibfnamefont {A.~M.}\ \bibnamefont
  {Dudzinski}}, \bibinfo {author} {\bibfnamefont {K.}~\bibnamefont {Reuter}},\
  and\ \bibinfo {author} {\bibfnamefont {V.~J.}\ \bibnamefont {Bukas}},\
  }\bibfield  {title} {\bibinfo {title} {{Origin of Electrocatalytic
  Selectivity during the Oxygen Reduction Reaction on {Au(111)}}},\ }\href
  {https://doi.org/10.1021/acscatal.4c04413} {\bibfield  {journal} {\bibinfo
  {journal} {ACS Catalysis}\ }\textbf {\bibinfo {volume} {15}},\ \bibinfo
  {pages} {5403} (\bibinfo {year} {2025})}\BibitemShut {NoStop}%
\bibitem [{\citenamefont {Ringe}\ \emph {et~al.}(2022)\citenamefont {Ringe},
  \citenamefont {H{\"o}rmann}, \citenamefont {Oberhofer},\ and\ \citenamefont
  {Reuter}}]{RingeHoermannOberhoferReuter2022}%
  \BibitemOpen
  \bibfield  {author} {\bibinfo {author} {\bibfnamefont {S.}~\bibnamefont
  {Ringe}}, \bibinfo {author} {\bibfnamefont {N.~G.}\ \bibnamefont
  {H{\"o}rmann}}, \bibinfo {author} {\bibfnamefont {H.}~\bibnamefont
  {Oberhofer}},\ and\ \bibinfo {author} {\bibfnamefont {K.}~\bibnamefont
  {Reuter}},\ }\bibfield  {title} {\bibinfo {title} {{Implicit Solvation
  Methods for Catalysis at Electrified Interfaces}},\ }\href
  {https://doi.org/10.1021/acs.chemrev.1c00675} {\bibfield  {journal} {\bibinfo
   {journal} {Chemical Reviews}\ }\textbf {\bibinfo {volume} {122}},\ \bibinfo
  {pages} {10777} (\bibinfo {year} {2022})}\BibitemShut {NoStop}%
\bibitem [{\citenamefont {Held}\ and\ \citenamefont
  {Walter}(2014)}]{HeldWalter2014}%
  \BibitemOpen
  \bibfield  {author} {\bibinfo {author} {\bibfnamefont {A.}~\bibnamefont
  {Held}}\ and\ \bibinfo {author} {\bibfnamefont {M.}~\bibnamefont {Walter}},\
  }\bibfield  {title} {\bibinfo {title} {{Simplified continuum solvent model
  with a smooth cavity based on volumetric data}},\ }\href
  {https://doi.org/10.1063/1.4900838} {\bibfield  {journal} {\bibinfo
  {journal} {Journal of Chemical Physics}\ }\textbf {\bibinfo {volume} {141}},\
  \bibinfo {pages} {174108} (\bibinfo {year} {2014})}\BibitemShut {NoStop}%
\bibitem [{\citenamefont {Jinnouchi}\ and\ \citenamefont
  {Anderson}(2008)}]{JinnouchiAnderson2008}%
  \BibitemOpen
  \bibfield  {author} {\bibinfo {author} {\bibfnamefont {R.}~\bibnamefont
  {Jinnouchi}}\ and\ \bibinfo {author} {\bibfnamefont {A.~B.}\ \bibnamefont
  {Anderson}},\ }\bibfield  {title} {\bibinfo {title} {{Electronic structure
  calculations of liquid-solid interfaces: Combination of density functional
  theory and modified Poisson-Boltzmann theory}},\ }\href
  {https://doi.org/10.1103/PhysRevB.77.245417} {\bibfield  {journal} {\bibinfo
  {journal} {Physical Review B}\ }\textbf {\bibinfo {volume} {77}},\ \bibinfo
  {pages} {245417} (\bibinfo {year} {2008})}\BibitemShut {NoStop}%
\bibitem [{\citenamefont {Letchworth-Weaver}\ and\ \citenamefont
  {Arias}(2012)}]{LetchworthWeaverArias2012}%
  \BibitemOpen
  \bibfield  {author} {\bibinfo {author} {\bibfnamefont {K.}~\bibnamefont
  {Letchworth-Weaver}}\ and\ \bibinfo {author} {\bibfnamefont {T.~A.}\
  \bibnamefont {Arias}},\ }\bibfield  {title} {\bibinfo {title} {{Joint density
  functional theory of the electrode-electrolyte interface: Application to
  fixed electrode potentials, interfacial capacitances, and potentials of zero
  charge}},\ }\href {https://doi.org/10.1103/PhysRevB.86.075140} {\bibfield
  {journal} {\bibinfo  {journal} {Physical Review B}\ }\textbf {\bibinfo
  {volume} {86}},\ \bibinfo {pages} {075140} (\bibinfo {year}
  {2012})}\BibitemShut {NoStop}%
\bibitem [{\citenamefont {Sundararaman}\ and\ \citenamefont
  {Schwarz}(2017)}]{SundararamanSchwarz2017}%
  \BibitemOpen
  \bibfield  {author} {\bibinfo {author} {\bibfnamefont {R.}~\bibnamefont
  {Sundararaman}}\ and\ \bibinfo {author} {\bibfnamefont {K.}~\bibnamefont
  {Schwarz}},\ }\bibfield  {title} {\bibinfo {title} {{Evaluating continuum
  solvation models for the electrode-electrolyte interface: Challenges and
  strategies for improvement}},\ }\href {https://doi.org/10.1063/1.4976971}
  {\bibfield  {journal} {\bibinfo  {journal} {Journal of Chemical Physics}\
  }\textbf {\bibinfo {volume} {146}},\ \bibinfo {pages} {084111} (\bibinfo
  {year} {2017})}\BibitemShut {NoStop}%
\bibitem [{\citenamefont {Mathew}\ \emph {et~al.}(2019)\citenamefont {Mathew},
  \citenamefont {Kolluru}, \citenamefont {Mula}, \citenamefont {Steinmann},\
  and\ \citenamefont {Hennig}}]{MathewKolluruMulaSteinmannHennig2019}%
  \BibitemOpen
  \bibfield  {author} {\bibinfo {author} {\bibfnamefont {K.}~\bibnamefont
  {Mathew}}, \bibinfo {author} {\bibfnamefont {V.~S.~C.}\ \bibnamefont
  {Kolluru}}, \bibinfo {author} {\bibfnamefont {S.}~\bibnamefont {Mula}},
  \bibinfo {author} {\bibfnamefont {S.~N.}\ \bibnamefont {Steinmann}},\ and\
  \bibinfo {author} {\bibfnamefont {R.~G.}\ \bibnamefont {Hennig}},\ }\bibfield
   {title} {\bibinfo {title} {{Implicit self-consistent electrolyte model in
  plane-wave density-functional theory}},\ }\href
  {https://doi.org/10.1063/1.5132354} {\bibfield  {journal} {\bibinfo
  {journal} {Journal of Chemical Physics}\ }\textbf {\bibinfo {volume} {151}},\
  \bibinfo {pages} {234101} (\bibinfo {year} {2019})}\BibitemShut {NoStop}%
\bibitem [{\citenamefont {Islam}\ \emph {et~al.}(2023)\citenamefont {Islam},
  \citenamefont {Khezeli}, \citenamefont {Ringe},\ and\ \citenamefont
  {Plaisance}}]{IslamKhezeliRingePlaisance2023}%
  \BibitemOpen
  \bibfield  {author} {\bibinfo {author} {\bibfnamefont {S.~M.~R.}\
  \bibnamefont {Islam}}, \bibinfo {author} {\bibfnamefont {F.}~\bibnamefont
  {Khezeli}}, \bibinfo {author} {\bibfnamefont {S.}~\bibnamefont {Ringe}},\
  and\ \bibinfo {author} {\bibfnamefont {C.}~\bibnamefont {Plaisance}},\
  }\bibfield  {title} {\bibinfo {title} {{An implicit electrolyte model for
  plane wave density functional theory exhibiting nonlinear response and a
  nonlocal cavity definition}},\ }\href {https://doi.org/10.1063/5.0176308}
  {\bibfield  {journal} {\bibinfo  {journal} {Journal of Chemical Physics}\
  }\textbf {\bibinfo {volume} {159}},\ \bibinfo {pages} {234117} (\bibinfo
  {year} {2023})}\BibitemShut {NoStop}%
\bibitem [{\citenamefont {Sundararaman}\ \emph {et~al.}(2017)\citenamefont
  {Sundararaman}, \citenamefont {Goddard},\ and\ \citenamefont
  {Arias}}]{SundararamanGoddardArias2017}%
  \BibitemOpen
  \bibfield  {author} {\bibinfo {author} {\bibfnamefont {R.}~\bibnamefont
  {Sundararaman}}, \bibinfo {author} {\bibfnamefont {W.~A.}\ \bibnamefont
  {Goddard}, \bibfnamefont {III}},\ and\ \bibinfo {author} {\bibfnamefont
  {T.~A.}\ \bibnamefont {Arias}},\ }\bibfield  {title} {\bibinfo {title}
  {{Grand canonical electronic density-functional theory: Algorithms and
  applications to electrochemistry}},\ }\href
  {https://doi.org/10.1063/1.4978411} {\bibfield  {journal} {\bibinfo
  {journal} {Journal of Chemical Physics}\ }\textbf {\bibinfo {volume} {146}},\
  \bibinfo {pages} {114104} (\bibinfo {year} {2017})}\BibitemShut {NoStop}%
\bibitem [{\citenamefont {H{\"o}rmann}\ \emph {et~al.}(2019)\citenamefont
  {H{\"o}rmann}, \citenamefont {Andreussi},\ and\ \citenamefont
  {Marzari}}]{HoermannAndreussiMarzari2019}%
  \BibitemOpen
  \bibfield  {author} {\bibinfo {author} {\bibfnamefont {N.~G.}\ \bibnamefont
  {H{\"o}rmann}}, \bibinfo {author} {\bibfnamefont {O.}~\bibnamefont
  {Andreussi}},\ and\ \bibinfo {author} {\bibfnamefont {N.}~\bibnamefont
  {Marzari}},\ }\bibfield  {title} {\bibinfo {title} {{Grand canonical
  simulations of electrochemical interfaces in implicit solvation models}},\
  }\href {https://doi.org/10.1063/1.5054580} {\bibfield  {journal} {\bibinfo
  {journal} {Journal of Chemical Physics}\ }\textbf {\bibinfo {volume} {150}},\
  \bibinfo {pages} {041730} (\bibinfo {year} {2019})}\BibitemShut {NoStop}%
\bibitem [{\citenamefont {Melander}\ \emph {et~al.}(2019)\citenamefont
  {Melander}, \citenamefont {Kuisma}, \citenamefont {Christensen},\ and\
  \citenamefont {Honkala}}]{MelanderKuismaChristensenHonkala2019}%
  \BibitemOpen
  \bibfield  {author} {\bibinfo {author} {\bibfnamefont {M.~M.}\ \bibnamefont
  {Melander}}, \bibinfo {author} {\bibfnamefont {M.~J.}\ \bibnamefont
  {Kuisma}}, \bibinfo {author} {\bibfnamefont {T.~E.~K.}\ \bibnamefont
  {Christensen}},\ and\ \bibinfo {author} {\bibfnamefont {K.}~\bibnamefont
  {Honkala}},\ }\bibfield  {title} {\bibinfo {title} {{Grand-canonical approach
  to density functional theory of electrocatalytic systems: Thermodynamics of
  solid-liquid interfaces at constant ion and electrode potentials}},\ }\href
  {https://doi.org/10.1063/1.5047829} {\bibfield  {journal} {\bibinfo
  {journal} {Journal of Chemical Physics}\ }\textbf {\bibinfo {volume} {150}},\
  \bibinfo {pages} {041706} (\bibinfo {year} {2019})}\BibitemShut {NoStop}%
\bibitem [{\citenamefont {Kastlunger}\ \emph {et~al.}(2018)\citenamefont
  {Kastlunger}, \citenamefont {Lindgren},\ and\ \citenamefont
  {Peterson}}]{KastlungerLindgrenPeterson2018}%
  \BibitemOpen
  \bibfield  {author} {\bibinfo {author} {\bibfnamefont {G.}~\bibnamefont
  {Kastlunger}}, \bibinfo {author} {\bibfnamefont {P.}~\bibnamefont
  {Lindgren}},\ and\ \bibinfo {author} {\bibfnamefont {A.~A.}\ \bibnamefont
  {Peterson}},\ }\bibfield  {title} {\bibinfo {title} {{Controlled-Potential
  Simulation of Elementary Electrochemical Reactions: Proton Discharge on Metal
  Surfaces}},\ }\href {https://doi.org/10.1021/acs.jpcc.8b02465} {\bibfield
  {journal} {\bibinfo  {journal} {Journal of Physical Chemistry C}\ }\textbf
  {\bibinfo {volume} {122}},\ \bibinfo {pages} {12771} (\bibinfo {year}
  {2018})}\BibitemShut {NoStop}%
\bibitem [{\citenamefont {H{\"o}rmann}\ \emph {et~al.}(2024)\citenamefont
  {H{\"o}rmann}, \citenamefont {Beinlich},\ and\ \citenamefont
  {Reuter}}]{HoermannBeinlichReuter2024}%
  \BibitemOpen
  \bibfield  {author} {\bibinfo {author} {\bibfnamefont {N.~G.}\ \bibnamefont
  {H{\"o}rmann}}, \bibinfo {author} {\bibfnamefont {S.~D.}\ \bibnamefont
  {Beinlich}},\ and\ \bibinfo {author} {\bibfnamefont {K.}~\bibnamefont
  {Reuter}},\ }\bibfield  {title} {\bibinfo {title} {{Converging Divergent
  Paths: Constant Charge vs Constant Potential Energetics in Computational
  Electrochemistry}},\ }\href {https://doi.org/10.1021/acs.jpcc.3c07954}
  {\bibfield  {journal} {\bibinfo  {journal} {Journal of Physical Chemistry C}\
  }\textbf {\bibinfo {volume} {128}},\ \bibinfo {pages} {5524} (\bibinfo {year}
  {2024})}\BibitemShut {NoStop}%
\bibitem [{\citenamefont {Kastlunger}\ \emph {et~al.}(2024)\citenamefont
  {Kastlunger}, \citenamefont {Vijay}, \citenamefont {Chen}, \citenamefont
  {Sharma},\ and\ \citenamefont
  {Peterson}}]{KastlungerVijayChenSharmaPeterson2024}%
  \BibitemOpen
  \bibfield  {author} {\bibinfo {author} {\bibfnamefont {G.}~\bibnamefont
  {Kastlunger}}, \bibinfo {author} {\bibfnamefont {S.}~\bibnamefont {Vijay}},
  \bibinfo {author} {\bibfnamefont {X.}~\bibnamefont {Chen}}, \bibinfo {author}
  {\bibfnamefont {S.}~\bibnamefont {Sharma}},\ and\ \bibinfo {author}
  {\bibfnamefont {A.}~\bibnamefont {Peterson}},\ }\bibfield  {title} {\bibinfo
  {title} {{On the Thermodynamic Equivalence of Grand Canonical, Infinite-Size,
  and Capacitor-Based Models in First-Principle Electrochemistry}},\ }\href
  {https://doi.org/10.1002/cphc.202300950} {\bibfield  {journal} {\bibinfo
  {journal} {ChemPhysChem}\ }\textbf {\bibinfo {volume} {25}},\ \bibinfo
  {pages} {e202300950} (\bibinfo {year} {2024})}\BibitemShut {NoStop}%
\bibitem [{\citenamefont {Beinlich}\ \emph
  {et~al.}(2023{\natexlab{a}})\citenamefont {Beinlich}, \citenamefont
  {Kastlunger}, \citenamefont {Reuter},\ and\ \citenamefont
  {H{\"o}rmann}}]{BeinlichKastlungerReuterHoermann2023}%
  \BibitemOpen
  \bibfield  {author} {\bibinfo {author} {\bibfnamefont {S.~D.}\ \bibnamefont
  {Beinlich}}, \bibinfo {author} {\bibfnamefont {G.}~\bibnamefont
  {Kastlunger}}, \bibinfo {author} {\bibfnamefont {K.}~\bibnamefont {Reuter}},\
  and\ \bibinfo {author} {\bibfnamefont {N.~G.}\ \bibnamefont {H{\"o}rmann}},\
  }\bibfield  {title} {\bibinfo {title} {{Controlled Electrochemical Barrier
  Calculations without Potential Control}},\ }\href
  {https://doi.org/10.1021/acs.jctc.3c00836} {\bibfield  {journal} {\bibinfo
  {journal} {Journal of Chemical Theory and Computation}\ }\textbf {\bibinfo
  {volume} {19}},\ \bibinfo {pages} {8323} (\bibinfo {year}
  {2023}{\natexlab{a}})}\BibitemShut {NoStop}%
\bibitem [{\citenamefont {H{\"o}rmann}(2025)}]{Hoermann2025GrandCanonical}%
  \BibitemOpen
  \bibfield  {author} {\bibinfo {author} {\bibfnamefont {N.~G.}\ \bibnamefont
  {H{\"o}rmann}},\ }\bibfield  {title} {\bibinfo {title} {{Grand canonical view
  on electrochemical energetics at applied potential in a nutshell}},\ }\href
  {https://doi.org/10.1016/j.coelec.2025.101656} {\bibfield  {journal}
  {\bibinfo  {journal} {Current Opinion in Electrochemistry}\ }\textbf
  {\bibinfo {volume} {51}},\ \bibinfo {pages} {101656} (\bibinfo {year}
  {2025})}\BibitemShut {NoStop}%
\bibitem [{\citenamefont {Oschinski}\ \emph {et~al.}(2026)\citenamefont
  {Oschinski}, \citenamefont {Reuter}, \citenamefont {H{\"o}rmann},\ and\
  \citenamefont {Kastlunger}}]{OschinskiReuterHoermannKastlunger2026}%
  \BibitemOpen
  \bibfield  {author} {\bibinfo {author} {\bibfnamefont {H.}~\bibnamefont
  {Oschinski}}, \bibinfo {author} {\bibfnamefont {K.}~\bibnamefont {Reuter}},
  \bibinfo {author} {\bibfnamefont {N.~G.}\ \bibnamefont {H{\"o}rmann}},\ and\
  \bibinfo {author} {\bibfnamefont {G.}~\bibnamefont {Kastlunger}},\ }\bibfield
   {title} {\bibinfo {title} {{On the Role of the Interfacial Capacitance in
  Grand-Canonical Simulations of Electrocatalysis}},\ }\href
  {https://doi.org/10.1021/acselectrochem.6c00369} {\bibfield  {journal}
  {\bibinfo  {journal} {ACS Electrochemistry}\ }\textbf {\bibinfo {volume}
  {2}},\ \bibinfo {pages} {2827} (\bibinfo {year} {2026})}\BibitemShut
  {NoStop}%
\bibitem [{\citenamefont {Bergmann}\ \emph {et~al.}(2025)\citenamefont
  {Bergmann}, \citenamefont {Bonnet}, \citenamefont {Marzari}, \citenamefont
  {Reuter},\ and\ \citenamefont
  {H{\"o}rmann}}]{BergmannBonnetMarzariReuterHoermann2025}%
  \BibitemOpen
  \bibfield  {author} {\bibinfo {author} {\bibfnamefont {N.}~\bibnamefont
  {Bergmann}}, \bibinfo {author} {\bibfnamefont {N.}~\bibnamefont {Bonnet}},
  \bibinfo {author} {\bibfnamefont {N.}~\bibnamefont {Marzari}}, \bibinfo
  {author} {\bibfnamefont {K.}~\bibnamefont {Reuter}},\ and\ \bibinfo {author}
  {\bibfnamefont {N.~G.}\ \bibnamefont {H{\"o}rmann}},\ }\bibfield  {title}
  {\bibinfo {title} {{Machine Learning the Energetics of Electrified
  Solid-Liquid Interfaces}},\ }\href {https://doi.org/10.1103/lm64-m3bn}
  {\bibfield  {journal} {\bibinfo  {journal} {Physical Review Letters}\
  }\textbf {\bibinfo {volume} {135}},\ \bibinfo {pages} {146201} (\bibinfo
  {year} {2025})}\BibitemShut {NoStop}%
\bibitem [{\citenamefont {Bergmann}\ \emph {et~al.}(2026)\citenamefont
  {Bergmann}, \citenamefont {Reuter},\ and\ \citenamefont
  {H{\"o}rmann}}]{BergmannReuterHoermann2026}%
  \BibitemOpen
  \bibfield  {author} {\bibinfo {author} {\bibfnamefont {N.}~\bibnamefont
  {Bergmann}}, \bibinfo {author} {\bibfnamefont {K.}~\bibnamefont {Reuter}},\
  and\ \bibinfo {author} {\bibfnamefont {N.~G.}\ \bibnamefont {H{\"o}rmann}},\
  }\bibfield  {title} {\bibinfo {title} {{Erasing dielectric breakdown
  artifacts to machine-learn charged Pt-water interfaces}},\ }\href
  {https://doi.org/10.1063/5.0323247} {\bibfield  {journal} {\bibinfo
  {journal} {Journal of Chemical Physics}\ }\textbf {\bibinfo {volume} {164}},\
  \bibinfo {pages} {174110} (\bibinfo {year} {2026})}\BibitemShut {NoStop}%
\bibitem [{\citenamefont {Shirts}\ and\ \citenamefont
  {Chodera}(2008)}]{ShirtsChodera2008}%
  \BibitemOpen
  \bibfield  {author} {\bibinfo {author} {\bibfnamefont {M.~R.}\ \bibnamefont
  {Shirts}}\ and\ \bibinfo {author} {\bibfnamefont {J.~D.}\ \bibnamefont
  {Chodera}},\ }\bibfield  {title} {\bibinfo {title} {{Statistically optimal
  analysis of samples from multiple equilibrium states}},\ }\href
  {https://doi.org/10.1063/1.2978177} {\bibfield  {journal} {\bibinfo
  {journal} {Journal of Chemical Physics}\ }\textbf {\bibinfo {volume} {129}},\
  \bibinfo {pages} {124105} (\bibinfo {year} {2008})}\BibitemShut {NoStop}%
\bibitem [{\citenamefont {Li}\ \emph {et~al.}(2025{\natexlab{a}})\citenamefont
  {Li}, \citenamefont {Reuter},\ and\ \citenamefont
  {H{\"o}rmann}}]{LiReuterHoermann2024}%
  \BibitemOpen
  \bibfield  {author} {\bibinfo {author} {\bibfnamefont {L.}~\bibnamefont
  {Li}}, \bibinfo {author} {\bibfnamefont {K.}~\bibnamefont {Reuter}},\ and\
  \bibinfo {author} {\bibfnamefont {N.~G.}\ \bibnamefont {H{\"o}rmann}},\
  }\bibfield  {title} {\bibinfo {title} {{Deciphering the Capacitance of the
  Pt(111)/Water Interface: A Micro- to Mesoscopic Investigation by AIMD and
  Implicit Solvation}},\ }\href
  {https://doi.org/10.1021/acselectrochem.4c00062} {\bibfield  {journal}
  {\bibinfo  {journal} {ACS Electrochemistry}\ }\textbf {\bibinfo {volume}
  {1}},\ \bibinfo {pages} {186} (\bibinfo {year}
  {2025}{\natexlab{a}})}\BibitemShut {NoStop}%
\bibitem [{\citenamefont {Li}\ \emph {et~al.}(2025{\natexlab{b}})\citenamefont
  {Li}, \citenamefont {Eggert}, \citenamefont {Reuter},\ and\ \citenamefont
  {H{\"o}rmann}}]{LiEggertReuterHoermann2025}%
  \BibitemOpen
  \bibfield  {author} {\bibinfo {author} {\bibfnamefont {L.}~\bibnamefont
  {Li}}, \bibinfo {author} {\bibfnamefont {T.}~\bibnamefont {Eggert}}, \bibinfo
  {author} {\bibfnamefont {K.}~\bibnamefont {Reuter}},\ and\ \bibinfo {author}
  {\bibfnamefont {N.~G.}\ \bibnamefont {H{\"o}rmann}},\ }\bibfield  {title}
  {\bibinfo {title} {{Electron Spillover into Water Layers: A Quantum Leap in
  Understanding Capacitance Behavior}},\ }\href
  {https://doi.org/10.1021/jacs.5c04728} {\bibfield  {journal} {\bibinfo
  {journal} {Journal of the American Chemical Society}\ }\textbf {\bibinfo
  {volume} {147}},\ \bibinfo {pages} {22778} (\bibinfo {year}
  {2025}{\natexlab{b}})}\BibitemShut {NoStop}%
\bibitem [{\citenamefont {Siepmann}\ and\ \citenamefont
  {Sprik}(1995)}]{SiepmannSprik1995}%
  \BibitemOpen
  \bibfield  {author} {\bibinfo {author} {\bibfnamefont {J.~I.}\ \bibnamefont
  {Siepmann}}\ and\ \bibinfo {author} {\bibfnamefont {M.}~\bibnamefont
  {Sprik}},\ }\bibfield  {title} {\bibinfo {title} {{Influence of surface
  topology and electrostatic potential on water/electrode systems}},\ }\href
  {https://doi.org/10.1063/1.469429} {\bibfield  {journal} {\bibinfo  {journal}
  {Journal of Chemical Physics}\ }\textbf {\bibinfo {volume} {102}},\ \bibinfo
  {pages} {511} (\bibinfo {year} {1995})}\BibitemShut {NoStop}%
\bibitem [{\citenamefont {Reed}\ \emph {et~al.}(2007)\citenamefont {Reed},
  \citenamefont {Lanning},\ and\ \citenamefont
  {Madden}}]{ReedLanningMadden2007}%
  \BibitemOpen
  \bibfield  {author} {\bibinfo {author} {\bibfnamefont {S.~K.}\ \bibnamefont
  {Reed}}, \bibinfo {author} {\bibfnamefont {O.~J.}\ \bibnamefont {Lanning}},\
  and\ \bibinfo {author} {\bibfnamefont {P.~A.}\ \bibnamefont {Madden}},\
  }\bibfield  {title} {\bibinfo {title} {{Electrochemical interface between an
  ionic liquid and a model metallic electrode}},\ }\href
  {https://doi.org/10.1063/1.2464084} {\bibfield  {journal} {\bibinfo
  {journal} {Journal of Chemical Physics}\ }\textbf {\bibinfo {volume} {126}},\
  \bibinfo {pages} {084704} (\bibinfo {year} {2007})}\BibitemShut {NoStop}%
\bibitem [{Spl()}]{SplitSupplement}%
  \BibitemOpen
  \href@noop {} {}\bibinfo {note} {See Supplemental Material at [URL will be
  inserted by publisher] for system and computational details, classical
  quadratic electrode models, constant-charge and constant-potential
  derivations and MBAR reconstruction, and whole-trajectory bootstrap sampling
  checks, which includes
  Refs.~\cite{MartinezEtAl2009Packmol,larsen2017atomic}}\BibitemShut {NoStop}%
\bibitem [{\citenamefont {Mart{\'i}nez}\ \emph {et~al.}(2009)\citenamefont
  {Mart{\'i}nez}, \citenamefont {Andrade}, \citenamefont {Birgin},\ and\
  \citenamefont {Mart{\'i}nez}}]{MartinezEtAl2009Packmol}%
  \BibitemOpen
  \bibfield  {author} {\bibinfo {author} {\bibfnamefont {L.}~\bibnamefont
  {Mart{\'i}nez}}, \bibinfo {author} {\bibfnamefont {R.}~\bibnamefont
  {Andrade}}, \bibinfo {author} {\bibfnamefont {E.~G.}\ \bibnamefont
  {Birgin}},\ and\ \bibinfo {author} {\bibfnamefont {J.~M.}\ \bibnamefont
  {Mart{\'i}nez}},\ }\bibfield  {title} {\bibinfo {title} {{{PACKMOL}: A
  package for building initial configurations for molecular dynamics
  simulations}},\ }\href {https://doi.org/10.1002/jcc.21224} {\bibfield
  {journal} {\bibinfo  {journal} {Journal of Computational Chemistry}\ }\textbf
  {\bibinfo {volume} {30}},\ \bibinfo {pages} {2157} (\bibinfo {year}
  {2009})}\BibitemShut {NoStop}%
\bibitem [{\citenamefont {Larsen}\ \emph {et~al.}(2017)\citenamefont {Larsen},
  \citenamefont {Mortensen}, \citenamefont {Blomqvist}, \citenamefont
  {Castelli}, \citenamefont {Christensen}, \citenamefont {Du{\l}ak},
  \citenamefont {Friis}, \citenamefont {Groves}, \citenamefont {Hammer},
  \citenamefont {Hargus}, \citenamefont {Hermes}, \citenamefont {Jennings},
  \citenamefont {Jensen}, \citenamefont {Kermode}, \citenamefont {Kitchin},
  \citenamefont {Kolsbjerg}, \citenamefont {Kubal}, \citenamefont {Kaasbjerg},
  \citenamefont {Lysgaard}, \citenamefont {Maronsson}, \citenamefont {Maxson},
  \citenamefont {Olsen}, \citenamefont {Pastewka}, \citenamefont {Peterson},
  \citenamefont {Rostgaard}, \citenamefont {Schi{\o}tz}, \citenamefont
  {Sch{\"u}tt}, \citenamefont {Strange}, \citenamefont {Thygesen},
  \citenamefont {Vegge}, \citenamefont {Vilhelmsen}, \citenamefont {Walter},
  \citenamefont {Zeng},\ and\ \citenamefont {Jacobsen}}]{larsen2017atomic}%
  \BibitemOpen
  \bibfield  {author} {\bibinfo {author} {\bibfnamefont {A.~H.}\ \bibnamefont
  {Larsen}}, \bibinfo {author} {\bibfnamefont {J.~J.}\ \bibnamefont
  {Mortensen}}, \bibinfo {author} {\bibfnamefont {J.}~\bibnamefont
  {Blomqvist}}, \bibinfo {author} {\bibfnamefont {I.~E.}\ \bibnamefont
  {Castelli}}, \bibinfo {author} {\bibfnamefont {R.}~\bibnamefont
  {Christensen}}, \bibinfo {author} {\bibfnamefont {M.}~\bibnamefont
  {Du{\l}ak}}, \bibinfo {author} {\bibfnamefont {J.}~\bibnamefont {Friis}},
  \bibinfo {author} {\bibfnamefont {M.~N.}\ \bibnamefont {Groves}}, \bibinfo
  {author} {\bibfnamefont {B.}~\bibnamefont {Hammer}}, \bibinfo {author}
  {\bibfnamefont {C.}~\bibnamefont {Hargus}}, \bibinfo {author} {\bibfnamefont
  {E.~D.}\ \bibnamefont {Hermes}}, \bibinfo {author} {\bibfnamefont {P.~C.}\
  \bibnamefont {Jennings}}, \bibinfo {author} {\bibfnamefont {P.~B.}\
  \bibnamefont {Jensen}}, \bibinfo {author} {\bibfnamefont {J.}~\bibnamefont
  {Kermode}}, \bibinfo {author} {\bibfnamefont {J.~R.}\ \bibnamefont
  {Kitchin}}, \bibinfo {author} {\bibfnamefont {E.~L.}\ \bibnamefont
  {Kolsbjerg}}, \bibinfo {author} {\bibfnamefont {J.}~\bibnamefont {Kubal}},
  \bibinfo {author} {\bibfnamefont {K.}~\bibnamefont {Kaasbjerg}}, \bibinfo
  {author} {\bibfnamefont {S.}~\bibnamefont {Lysgaard}}, \bibinfo {author}
  {\bibfnamefont {J.~B.}\ \bibnamefont {Maronsson}}, \bibinfo {author}
  {\bibfnamefont {T.}~\bibnamefont {Maxson}}, \bibinfo {author} {\bibfnamefont
  {T.}~\bibnamefont {Olsen}}, \bibinfo {author} {\bibfnamefont
  {L.}~\bibnamefont {Pastewka}}, \bibinfo {author} {\bibfnamefont
  {A.}~\bibnamefont {Peterson}}, \bibinfo {author} {\bibfnamefont
  {C.}~\bibnamefont {Rostgaard}}, \bibinfo {author} {\bibfnamefont
  {J.}~\bibnamefont {Schi{\o}tz}}, \bibinfo {author} {\bibfnamefont
  {O.}~\bibnamefont {Sch{\"u}tt}}, \bibinfo {author} {\bibfnamefont
  {M.}~\bibnamefont {Strange}}, \bibinfo {author} {\bibfnamefont {K.~S.}\
  \bibnamefont {Thygesen}}, \bibinfo {author} {\bibfnamefont {T.}~\bibnamefont
  {Vegge}}, \bibinfo {author} {\bibfnamefont {L.}~\bibnamefont {Vilhelmsen}},
  \bibinfo {author} {\bibfnamefont {M.}~\bibnamefont {Walter}}, \bibinfo
  {author} {\bibfnamefont {Z.}~\bibnamefont {Zeng}},\ and\ \bibinfo {author}
  {\bibfnamefont {K.~W.}\ \bibnamefont {Jacobsen}},\ }\bibfield  {title}
  {\bibinfo {title} {{The atomic simulation environment---a {Python} library
  for working with atoms}},\ }\href {https://doi.org/10.1088/1361-648X/aa680e}
  {\bibfield  {journal} {\bibinfo  {journal} {Journal of Physics: Condensed
  Matter}\ }\textbf {\bibinfo {volume} {29}},\ \bibinfo {pages} {273002}
  (\bibinfo {year} {2017})}\BibitemShut {NoStop}%
\bibitem [{\citenamefont {Bonnet}\ \emph {et~al.}(2012)\citenamefont {Bonnet},
  \citenamefont {Morishita}, \citenamefont {Sugino},\ and\ \citenamefont
  {Otani}}]{BonnetMorishitaSuginoOtani2012}%
  \BibitemOpen
  \bibfield  {author} {\bibinfo {author} {\bibfnamefont {N.}~\bibnamefont
  {Bonnet}}, \bibinfo {author} {\bibfnamefont {T.}~\bibnamefont {Morishita}},
  \bibinfo {author} {\bibfnamefont {O.}~\bibnamefont {Sugino}},\ and\ \bibinfo
  {author} {\bibfnamefont {M.}~\bibnamefont {Otani}},\ }\bibfield  {title}
  {\bibinfo {title} {{First-Principles Molecular Dynamics at a Constant
  Electrode Potential}},\ }\href
  {https://doi.org/10.1103/PhysRevLett.109.266101} {\bibfield  {journal}
  {\bibinfo  {journal} {Physical Review Letters}\ }\textbf {\bibinfo {volume}
  {109}},\ \bibinfo {pages} {266101} (\bibinfo {year} {2012})}\BibitemShut
  {NoStop}%
\bibitem [{\citenamefont {Dei{\ss}enbeck}\ \emph {et~al.}(2021)\citenamefont
  {Dei{\ss}enbeck}, \citenamefont {Freysoldt}, \citenamefont {Todorova},
  \citenamefont {Neugebauer},\ and\ \citenamefont
  {Wippermann}}]{DeissenbeckEtAl2021}%
  \BibitemOpen
  \bibfield  {author} {\bibinfo {author} {\bibfnamefont {F.}~\bibnamefont
  {Dei{\ss}enbeck}}, \bibinfo {author} {\bibfnamefont {C.}~\bibnamefont
  {Freysoldt}}, \bibinfo {author} {\bibfnamefont {M.}~\bibnamefont {Todorova}},
  \bibinfo {author} {\bibfnamefont {J.}~\bibnamefont {Neugebauer}},\ and\
  \bibinfo {author} {\bibfnamefont {S.}~\bibnamefont {Wippermann}},\ }\bibfield
   {title} {\bibinfo {title} {{Dielectric Properties of Nanoconfined Water: A
  Canonical Thermopotentiostat Approach}},\ }\href
  {https://doi.org/10.1103/PhysRevLett.126.136803} {\bibfield  {journal}
  {\bibinfo  {journal} {Physical Review Letters}\ }\textbf {\bibinfo {volume}
  {126}},\ \bibinfo {pages} {136803} (\bibinfo {year} {2021})}\BibitemShut
  {NoStop}%
\bibitem [{\citenamefont {Dei{\ss}enbeck}\ and\ \citenamefont
  {Wippermann}(2023)}]{DeissenbeckWippermann2023}%
  \BibitemOpen
  \bibfield  {author} {\bibinfo {author} {\bibfnamefont {F.}~\bibnamefont
  {Dei{\ss}enbeck}}\ and\ \bibinfo {author} {\bibfnamefont {S.}~\bibnamefont
  {Wippermann}},\ }\bibfield  {title} {\bibinfo {title} {{Dielectric Properties
  of Nanoconfined Water from {Ab Initio} Thermopotentiostat Molecular
  Dynamics}},\ }\href {https://doi.org/10.1021/acs.jctc.2c00959} {\bibfield
  {journal} {\bibinfo  {journal} {Journal of Chemical Theory and Computation}\
  }\textbf {\bibinfo {volume} {19}},\ \bibinfo {pages} {1035} (\bibinfo {year}
  {2023})}\BibitemShut {NoStop}%
\bibitem [{\citenamefont {Zwanzig}(1954)}]{Zwanzig1954}%
  \BibitemOpen
  \bibfield  {author} {\bibinfo {author} {\bibfnamefont {R.~W.}\ \bibnamefont
  {Zwanzig}},\ }\bibfield  {title} {\bibinfo {title} {{High-Temperature
  Equation of State by a Perturbation Method. I. Nonpolar Gases}},\ }\href
  {https://doi.org/10.1063/1.1740409} {\bibfield  {journal} {\bibinfo
  {journal} {Journal of Chemical Physics}\ }\textbf {\bibinfo {volume} {22}},\
  \bibinfo {pages} {1420} (\bibinfo {year} {1954})}\BibitemShut {NoStop}%
\bibitem [{\citenamefont {Bennett}(1976)}]{Bennett1976}%
  \BibitemOpen
  \bibfield  {author} {\bibinfo {author} {\bibfnamefont {C.~H.}\ \bibnamefont
  {Bennett}},\ }\bibfield  {title} {\bibinfo {title} {{Efficient estimation of
  free energy differences from Monte Carlo data}},\ }\href
  {https://doi.org/10.1016/0021-9991(76)90078-4} {\bibfield  {journal}
  {\bibinfo  {journal} {Journal of Computational Physics}\ }\textbf {\bibinfo
  {volume} {22}},\ \bibinfo {pages} {245} (\bibinfo {year} {1976})}\BibitemShut
  {NoStop}%
\bibitem [{\citenamefont {Chen}\ \emph {et~al.}(2023)\citenamefont {Chen},
  \citenamefont {El~Khatib}, \citenamefont {Lindgren}, \citenamefont {Willard},
  \citenamefont {Medford},\ and\ \citenamefont
  {Peterson}}]{ChenEtAl2023GrandCanonicalLearning}%
  \BibitemOpen
  \bibfield  {author} {\bibinfo {author} {\bibfnamefont {X.}~\bibnamefont
  {Chen}}, \bibinfo {author} {\bibfnamefont {M.}~\bibnamefont {El~Khatib}},
  \bibinfo {author} {\bibfnamefont {P.}~\bibnamefont {Lindgren}}, \bibinfo
  {author} {\bibfnamefont {A.}~\bibnamefont {Willard}}, \bibinfo {author}
  {\bibfnamefont {A.~J.}\ \bibnamefont {Medford}},\ and\ \bibinfo {author}
  {\bibfnamefont {A.~A.}\ \bibnamefont {Peterson}},\ }\bibfield  {title}
  {\bibinfo {title} {{Atomistic learning in the electronically grand-canonical
  ensemble}},\ }\href {https://doi.org/10.1038/s41524-023-01007-6} {\bibfield
  {journal} {\bibinfo  {journal} {npj Computational Materials}\ }\textbf
  {\bibinfo {volume} {9}},\ \bibinfo {pages} {73} (\bibinfo {year}
  {2023})}\BibitemShut {NoStop}%
\bibitem [{\citenamefont {Tian}\ \emph {et~al.}(2025)\citenamefont {Tian},
  \citenamefont {Tosello~Gardini}, \citenamefont {Raucci}, \citenamefont
  {Xiao}, \citenamefont {Zhuo},\ and\ \citenamefont
  {Parrinello}}]{TianEtAl2025PotentialWaterDynamics}%
  \BibitemOpen
  \bibfield  {author} {\bibinfo {author} {\bibfnamefont {X.}~\bibnamefont
  {Tian}}, \bibinfo {author} {\bibfnamefont {A.}~\bibnamefont
  {Tosello~Gardini}}, \bibinfo {author} {\bibfnamefont {U.}~\bibnamefont
  {Raucci}}, \bibinfo {author} {\bibfnamefont {H.}~\bibnamefont {Xiao}},
  \bibinfo {author} {\bibfnamefont {Y.}~\bibnamefont {Zhuo}},\ and\ \bibinfo
  {author} {\bibfnamefont {M.}~\bibnamefont {Parrinello}},\ }\bibfield  {title}
  {\bibinfo {title} {{Electrochemical potential-driven water dynamics control
  {CO$_2$} electroreduction at the {Ag/H$_2$O} interface}},\ }\href
  {https://doi.org/10.1038/s41467-025-65630-1} {\bibfield  {journal} {\bibinfo
  {journal} {Nature Communications}\ }\textbf {\bibinfo {volume} {16}},\
  \bibinfo {pages} {10636} (\bibinfo {year} {2025})}\BibitemShut {NoStop}%
\bibitem [{\citenamefont {Bianchi}\ \emph {et~al.}(2026)\citenamefont
  {Bianchi}, \citenamefont {Re~Fiorentin}, \citenamefont {Risplendi},
  \citenamefont {Pirri}, \citenamefont {Parrinello}, \citenamefont {Bonati},\
  and\ \citenamefont {Cicero}}]{BianchiEtAl2026TRECI}%
  \BibitemOpen
  \bibfield  {author} {\bibinfo {author} {\bibfnamefont {M.~G.}\ \bibnamefont
  {Bianchi}}, \bibinfo {author} {\bibfnamefont {M.}~\bibnamefont
  {Re~Fiorentin}}, \bibinfo {author} {\bibfnamefont {F.}~\bibnamefont
  {Risplendi}}, \bibinfo {author} {\bibfnamefont {C.~F.}\ \bibnamefont
  {Pirri}}, \bibinfo {author} {\bibfnamefont {M.}~\bibnamefont {Parrinello}},
  \bibinfo {author} {\bibfnamefont {L.}~\bibnamefont {Bonati}},\ and\ \bibinfo
  {author} {\bibfnamefont {G.}~\bibnamefont {Cicero}},\ }\bibfield  {title}
  {\bibinfo {title} {{Electrified metal--water interfaces at constant
  potential: Data-efficient transfer learning for machine-learning-based
  molecular dynamics}},\ }\href {https://doi.org/10.1016/j.esci.2026.100642}
  {\bibfield  {journal} {\bibinfo  {journal} {eScience}\ ,\ \bibinfo {pages}
  {100642}} (\bibinfo {year} {2026})},\ \bibinfo {note} {published online 5
  September 2026}\BibitemShut {NoStop}%
\bibitem [{\citenamefont {Chen}\ \emph {et~al.}(2025)\citenamefont {Chen},
  \citenamefont {Qi}, \citenamefont {Zhu}, \citenamefont {Li}, \citenamefont
  {Jiang}, \citenamefont {Li},\ and\ \citenamefont
  {Liu}}]{ChenEtAl2025GrandCanonicalEquivariant}%
  \BibitemOpen
  \bibfield  {author} {\bibinfo {author} {\bibfnamefont {J.-L.}\ \bibnamefont
  {Chen}}, \bibinfo {author} {\bibfnamefont {X.-Z.}\ \bibnamefont {Qi}},
  \bibinfo {author} {\bibfnamefont {J.}~\bibnamefont {Zhu}}, \bibinfo {author}
  {\bibfnamefont {J.}~\bibnamefont {Li}}, \bibinfo {author} {\bibfnamefont
  {X.-C.}\ \bibnamefont {Jiang}}, \bibinfo {author} {\bibfnamefont {W.-X.}\
  \bibnamefont {Li}},\ and\ \bibinfo {author} {\bibfnamefont {J.-X.}\
  \bibnamefont {Liu}},\ }\bibfield  {title} {\bibinfo {title} {{Grand-Canonical
  Equivariant Neural Potentials for Electrochemical Interfaces}},\ }\href
  {https://doi.org/10.1021/acs.jctc.5c01381} {\bibfield  {journal} {\bibinfo
  {journal} {Journal of Chemical Theory and Computation}\ }\textbf {\bibinfo
  {volume} {21}},\ \bibinfo {pages} {11039} (\bibinfo {year}
  {2025})}\BibitemShut {NoStop}%
\bibitem [{\citenamefont {Stenberg}\ \emph {et~al.}(2023)\citenamefont
  {Stenberg}, \citenamefont {Vo}, \citenamefont {Woodward},\ and\ \citenamefont
  {Forsman}}]{StenbergVoWoodwardForsman2023}%
  \BibitemOpen
  \bibfield  {author} {\bibinfo {author} {\bibfnamefont {S.}~\bibnamefont
  {Stenberg}}, \bibinfo {author} {\bibfnamefont {P.}~\bibnamefont {Vo}},
  \bibinfo {author} {\bibfnamefont {C.~E.}\ \bibnamefont {Woodward}},\ and\
  \bibinfo {author} {\bibfnamefont {J.}~\bibnamefont {Forsman}},\ }\bibfield
  {title} {\bibinfo {title} {{Simulations of phase transitions and capacitance,
  of simple ionic fluids in porous electrodes}},\ }\href
  {https://doi.org/10.1016/j.electacta.2022.141440} {\bibfield  {journal}
  {\bibinfo  {journal} {Electrochimica Acta}\ }\textbf {\bibinfo {volume}
  {437}},\ \bibinfo {pages} {141440} (\bibinfo {year} {2023})}\BibitemShut
  {NoStop}%
\bibitem [{\citenamefont {Shin}\ \emph {et~al.}(2022)\citenamefont {Shin},
  \citenamefont {Kim}, \citenamefont {Bae}, \citenamefont {Ringe},
  \citenamefont {Choi}, \citenamefont {Lim}, \citenamefont {Choi},\ and\
  \citenamefont {Kim}}]{ShinEtAl2022}%
  \BibitemOpen
  \bibfield  {author} {\bibinfo {author} {\bibfnamefont {S.-J.}\ \bibnamefont
  {Shin}}, \bibinfo {author} {\bibfnamefont {D.~H.}\ \bibnamefont {Kim}},
  \bibinfo {author} {\bibfnamefont {G.}~\bibnamefont {Bae}}, \bibinfo {author}
  {\bibfnamefont {S.}~\bibnamefont {Ringe}}, \bibinfo {author} {\bibfnamefont
  {H.}~\bibnamefont {Choi}}, \bibinfo {author} {\bibfnamefont {H.-K.}\
  \bibnamefont {Lim}}, \bibinfo {author} {\bibfnamefont {C.~H.}\ \bibnamefont
  {Choi}},\ and\ \bibinfo {author} {\bibfnamefont {H.}~\bibnamefont {Kim}},\
  }\bibfield  {title} {\bibinfo {title} {{On the importance of the electric
  double layer structure in aqueous electrocatalysis}},\ }\href
  {https://doi.org/10.1038/s41467-021-27909-x} {\bibfield  {journal} {\bibinfo
  {journal} {Nature Communications}\ }\textbf {\bibinfo {volume} {13}},\
  \bibinfo {pages} {174} (\bibinfo {year} {2022})}\BibitemShut {NoStop}%
\bibitem [{\citenamefont {Kim}\ \emph {et~al.}(2026)\citenamefont {Kim},
  \citenamefont {Kim}, \citenamefont {Cho}, \citenamefont {Shin}, \citenamefont
  {Choi},\ and\ \citenamefont {Kim}}]{KimEtAl2026}%
  \BibitemOpen
  \bibfield  {author} {\bibinfo {author} {\bibfnamefont {M.~M.}\ \bibnamefont
  {Kim}}, \bibinfo {author} {\bibfnamefont {D.~H.}\ \bibnamefont {Kim}},
  \bibinfo {author} {\bibfnamefont {J.}~\bibnamefont {Cho}}, \bibinfo {author}
  {\bibfnamefont {S.-J.}\ \bibnamefont {Shin}}, \bibinfo {author}
  {\bibfnamefont {C.~H.}\ \bibnamefont {Choi}},\ and\ \bibinfo {author}
  {\bibfnamefont {H.}~\bibnamefont {Kim}},\ }\bibfield  {title} {\bibinfo
  {title} {{Electric double layer structure in concentrated aqueous
  solution}},\ }\href {https://doi.org/10.1038/s41467-026-70322-5} {\bibfield
  {journal} {\bibinfo  {journal} {Nature Communications}\ }\textbf {\bibinfo
  {volume} {17}},\ \bibinfo {pages} {3645} (\bibinfo {year}
  {2026})}\BibitemShut {NoStop}%
\bibitem [{\citenamefont {Pajkossy}\ and\ \citenamefont
  {Kolb}(2001)}]{PajkossyKolb2001}%
  \BibitemOpen
  \bibfield  {author} {\bibinfo {author} {\bibfnamefont {T.}~\bibnamefont
  {Pajkossy}}\ and\ \bibinfo {author} {\bibfnamefont {D.~M.}\ \bibnamefont
  {Kolb}},\ }\bibfield  {title} {\bibinfo {title} {{Double layer capacitance of
  Pt(111) single crystal electrodes}},\ }\href
  {https://doi.org/10.1016/S0013-4686(01)00597-7} {\bibfield  {journal}
  {\bibinfo  {journal} {Electrochimica Acta}\ }\textbf {\bibinfo {volume}
  {46}},\ \bibinfo {pages} {3063} (\bibinfo {year} {2001})}\BibitemShut
  {NoStop}%
\bibitem [{\citenamefont {Pajkossy}\ and\ \citenamefont
  {Kolb}(2003)}]{PajkossyKolb2003}%
  \BibitemOpen
  \bibfield  {author} {\bibinfo {author} {\bibfnamefont {T.}~\bibnamefont
  {Pajkossy}}\ and\ \bibinfo {author} {\bibfnamefont {D.~M.}\ \bibnamefont
  {Kolb}},\ }\bibfield  {title} {\bibinfo {title} {{On the origin of the double
  layer capacitance maximum of {Pt(111)} single crystal electrodes}},\ }\href
  {https://doi.org/10.1016/S1388-2481(03)00046-8} {\bibfield  {journal}
  {\bibinfo  {journal} {Electrochemistry Communications}\ }\textbf {\bibinfo
  {volume} {5}},\ \bibinfo {pages} {283} (\bibinfo {year} {2003})}\BibitemShut
  {NoStop}%
\bibitem [{\citenamefont {Bouzid}\ and\ \citenamefont
  {Pasquarello}(2018)}]{BouzidPasquarello2018}%
  \BibitemOpen
  \bibfield  {author} {\bibinfo {author} {\bibfnamefont {A.}~\bibnamefont
  {Bouzid}}\ and\ \bibinfo {author} {\bibfnamefont {A.}~\bibnamefont
  {Pasquarello}},\ }\bibfield  {title} {\bibinfo {title} {{Atomic-Scale
  Simulation of Electrochemical Processes at Electrode/Water Interfaces under
  Referenced Bias Potential}},\ }\href
  {https://doi.org/10.1021/acs.jpclett.8b00573} {\bibfield  {journal} {\bibinfo
   {journal} {Journal of Physical Chemistry Letters}\ }\textbf {\bibinfo
  {volume} {9}},\ \bibinfo {pages} {1880} (\bibinfo {year} {2018})}\BibitemShut
  {NoStop}%
\bibitem [{\citenamefont {Beinlich}\ \emph
  {et~al.}(2023{\natexlab{b}})\citenamefont {Beinlich}, \citenamefont
  {Kastlunger}, \citenamefont {Reuter},\ and\ \citenamefont
  {H{\"o}rmann}}]{BeinlichARXIV}%
  \BibitemOpen
  \bibfield  {author} {\bibinfo {author} {\bibfnamefont {S.~D.}\ \bibnamefont
  {Beinlich}}, \bibinfo {author} {\bibfnamefont {G.}~\bibnamefont
  {Kastlunger}}, \bibinfo {author} {\bibfnamefont {K.}~\bibnamefont {Reuter}},\
  and\ \bibinfo {author} {\bibfnamefont {N.~G.}\ \bibnamefont {H{\"o}rmann}},\
  }\href {https://doi.org/10.48550/arXiv.2307.09817} {\bibinfo {title} {{A
  Theoretical Investigation of the Grand- and the Canonical Potential Energy
  Surface: The Interplay between Electronic and Geometric Response at
  Electrified Interfaces}}} (\bibinfo {year} {2023}{\natexlab{b}}),\ \Eprint
  {https://arxiv.org/abs/2307.09817} {arXiv:2307.09817 [physics.chem-ph]}
  \BibitemShut {NoStop}%
\end{thebibliography}%
\end{document}